\documentclass[11pt,a4paper]{article}
\usepackage[margin=22mm,headheight=14pt]{geometry}
\usepackage[T1]{fontenc}
\usepackage[utf8]{inputenc}
\usepackage{lmodern}
\usepackage{microtype}
\usepackage{amsmath,amssymb,amsthm,mathtools}
\usepackage{booktabs,array,longtable,enumitem,titlesec,needspace,placeins}
\usepackage{xcolor,tikz}
\usetikzlibrary{calc,positioning}
\usepackage[font=small,labelfont=bf]{caption}
\usepackage[hidelinks]{hyperref}
\usepackage{bookmark}
\definecolor{bluept}{RGB}{32,79,132}
\definecolor{redpt}{RGB}{181,56,53}
\renewcommand{\arraystretch}{1.12}
\setlist{itemsep=2pt,topsep=4pt,leftmargin=2em}
\renewcommand{\thesection}{\Roman{section}}

\titleformat{\section}{\centering\normalfont\bfseries}{\thesection.}{.6em}{}
\titleformat{\subsection}{\normalfont\itshape}{\Alph{subsection}.}{.6em}{}
\titlespacing*{\section}{0pt}{3ex plus .5ex}{1.4ex}
\titlespacing*{\subsection}{0pt}{2.1ex plus .4ex}{1ex}
\numberwithin{equation}{section}
\titleformat{\subsubsection}[runin]{\normalfont\itshape}{\arabic{subsubsection})}{.4em}{}[.]
\titlespacing*{\subsubsection}{0pt}{1.4ex}{.7em}
\newcommand{\bh}{\mathbf{h}}
\newcommand{\br}{\mathbf{r}}
\newcommand{\bs}{\mathbf s}
\newcommand{\R}{\mathbb R}
\newcommand{\Z}{\mathbb Z}
\newcommand{\Iv}{\mathbb I_v}
\newcommand{\ind}{\mathbf 1}
\newcommand{\Span}{\operatorname{span}}
\newcommand{\Lin}{\operatorname{Lin}}

\newcommand{\TT}{\mathrm{(T)}}
\newcommand{\QQ}{\mathrm{(Q)}}
\newcommand{\Pset}{P}
\newcommand{\vv}{\mathbb Z_{>0}}
\theoremstyle{plain}
\newtheorem{theorem}{Theorem}[section]
\newtheorem{lemma}[theorem]{Lemma}
\newtheorem{proposition}[theorem]{Proposition}
\newtheorem{corollary}[theorem]{Corollary}
\theoremstyle{definition}
\newtheorem{definition}[theorem]{Definition}
\newtheorem{example}{Example}[section]

\hypersetup{pdftitle={Entropy Functions on Two-Dimensional Matroidal Faces of the Polymatroidal Region},pdfauthor={Kaizhe He and Qi Chen}}
\title{\Large\bfseries Entropy Functions on Two-Dimensional Matroidal Faces\\[2pt]of the Polymatroidal Region}
\author{Kaizhe He and Qi Chen}
\makeatletter
\renewcommand{\@maketitle}{%
  \begingroup
  \centering
  {\@title\par}
  \vspace{7pt}
  {\large\@author\par}
  \vspace{3pt}
  {\small School of Telecommunications Engineering, Xidian University, Shaanxi, China\par
   \href{mailto:kz.he@stu.xidian.edu.cn}{\nolinkurl{kz.he@stu.xidian.edu.cn}},\quad
   \href{mailto:qichen@xidian.edu.cn}{\nolinkurl{qichen@xidian.edu.cn}}\par}
  \endgroup
}
\makeatother
\date{}
\begin{document}
\maketitle

\begin{abstract}
We classify the entropy regions of two-dimensional faces of the polymatroidal region spanned by matroid rank functions $\br_1$ and $\br_2$ on an arbitrary finite ground set.
We call $(a,b)$ entropic if $a\br_1+b\br_2$ is an entropy function.
When one matroid has rank one, we use circuit restrictions to classify the faces as all-entropic, of Mat\'u\v s type, of Chen--Yeung type, or non-entropic.
When both ranks are at least two, an entropic pair with $2^{a+b}$ nonintegral exists precisely when each ray contains a nonzero entropy function and all nonloops of one matroid lie in a single parallel class of the other.
We determine the entropy region of every such face exactly.
For all faces with both ranks at least two, the entropic points on each line $a+b=\log v$, with $v$ a positive integer, form a finite union of closed segments and isolated points.
If one line contains infinitely many entropic points, one matroid is an elementary quotient of the other.
\end{abstract}
\begingroup
\renewcommand{\thefootnote}{}
\footnotetext[0]{The results for faces with a rank-one matroid were presented in part at the 2026 IEEE International Symposium on Information Theory (ISIT), Guangzhou, China~\cite{RankOne}.}
\endgroup

\section{Introduction}
How much do the entropy functions on the two extreme rays of a face tell us about the entropy functions in its relative interior?
Consider the two faces on four elements in Figure~\ref{fig:overview}(b) and (c).
In the coordinates $(a,b)$ given by their generating rank functions, the faces have identical entropic points on both axes.
Yet on the segment $a+b=\log5$, every point is entropic in (b), whereas only the endpoints are entropic in (c).

Let $N_n=\{1,\ldots,n\}$ and let $X_{N_n}=(X_i:i\in N_n)$ be a vector of finite-valued random variables.
For $A\subseteq N_n$, write $X_A=(X_i:i\in A)$.
The \emph{entropy function} of $X_{N_n}$ is the set function $\bh(A)=H(X_A)$, with $\bh(\varnothing)=0$.
We call $X_{N_n}$ a \emph{characterizing random vector} for $\bh$.
The set of all such functions is the \emph{entropy region} $\Gamma_n^*$ in the space $\mathcal H_n=\R^{2^{N_n}}$ of real set functions on $N_n$.
All logarithms are to base two.

The Shannon inequalities give a polyhedral outer bound on $\Gamma_n^*$. For all $A,B\subseteq N_n$, every entropy function satisfies
\begin{equation}\label{eq:gamma}
\begin{aligned}
\bh(A)&\ge0,\\
\bh(A)&\le\bh(B)\quad\text{if }A\subseteq B,\\
\bh(A)+\bh(B)&\ge\bh(A\cap B)+\bh(A\cup B).
\end{aligned}
\end{equation}
The normalized set functions satisfying~\eqref{eq:gamma} form the \emph{polymatroidal region} $\Gamma_n$.
We call $n$ the \emph{degree} of a polymatroid on $N_n$ and of any face of $\Gamma_n$.
For a face $F$, we seek to describe its entropy region $F^*=F\cap\Gamma_n^*$.

A two-dimensional face $F$ is \emph{matroidal} if its extreme rays are generated by the rank functions $\br_{M_1}$ and $\br_{M_2}$ of two matroids.
Every $\bh\in F$ has a unique expression
\[
   \bh=a\br_{M_1}+b\br_{M_2},\qquad a,b\ge0.
\]
We identify $\bh$ with $(a,b)$ and call the pair \emph{entropic} if $\bh\in\Gamma_n^*$.
Thus the two rays become the coordinate axes, and the pairs with $a,b>0$ form the relative interior of $F$.

Mat\'u\v s~\cite{Matus2006} and Chen and Yeung~\cite{ChenYeung} characterized the entropy regions of two different faces of degree three.
Liu and Chen, joined by Cheng in Part~II, characterized the entropy regions of all 59 symmetry types of two-dimensional faces of $\Gamma_4$~\cite{PartI,PartII,PartIII}.

We classify two-dimensional matroidal faces of arbitrary degree.
Section~\ref{sec:formulation} introduces the notation and the characterization of entropic multiples of a matroid rank function.
In Section~\ref{sec:rankone}, one matroid has rank one.
Restricting to circuits of the other matroid reveals when its coefficient must be the logarithm of an integer and when it can vary continuously.
In Section~\ref{sec:main}, both ranks are at least two.
We first determine exactly when $2^{a+b}$ can fail to be an integer at an entropic point.
We then show that, on each line $a+b=\log v$, infinitely many entropic points force both an entropic segment and an elementary quotient relation between the matroids.
Table~\ref{tab:bounds} distinguishes the cases in which we determine $F^*$ exactly from those in which we give inner and outer bounds.

\par\medskip\noindent\begin{minipage}{\linewidth}
\captionsetup{hypcap=false}
\captionof{table}{Entropy regions of two-dimensional matroidal faces.}\label{tab:bounds}
\small
Here $F_+^*=F^*\cap\R_{>0}^2$ and $\chi_P=\{v\in\Z_{>0}:(\log v)\br_P\in\Gamma_n^*\}$.
Throughout the table, $a,b\ge0$ and $u,v$ are positive integers. An entry spanning the last two columns gives an exact characterization.
\par\smallskip
\setlength{\tabcolsep}{4pt}
\renewcommand{\arraystretch}{1.14}
\begin{tabular}{@{}>{\raggedright\arraybackslash}p{.157\linewidth}>{\raggedright\arraybackslash}p{.355\linewidth}>{\raggedright\arraybackslash}p{.213\linewidth}>{\raggedright\arraybackslash}p{\dimexpr.275\linewidth-6\tabcolsep\relax}@{}}
\toprule
\textbf{Type}&\textbf{Criterion}&\textbf{Inner bound}&\textbf{Outer bound}\\
\midrule
\multicolumn{4}{@{}l@{}}{\textbf{One rank-one matroid}\quad $F=\langle M,U_{1,k}^{\alpha,n}\rangle$, \ $B=N_n\setminus L(M)$, \ $m=\lceil2^a\rceil$ \quad (Theorem~\ref{thm:r1decision})}\\
\addlinespace[3pt]
All-entropic & $\chi_M\ne\{1\}$ and either $r_M=1$ or $B\subseteq\alpha$
& \multicolumn{2}{@{\hskip\tabcolsep}l@{}}{$F_+^*=\R_{>0}^2$ with axes as in~\eqref{eq:r1axes}}\\
\addlinespace[4pt]
Mat\'u\v s & $r_M=2$ and $\alpha=B\setminus P$ for a parallel class $P$ of $M$
& $a+b\ge\log m$ and $m\in\chi_M$ & $a+b\ge\log m$\\
\addlinespace[4pt]
Chen--Yeung & $F_+^*\ne\varnothing$ and every entropic pair has $a=\log v$
& $a=\log v$, $v\in\chi_M$ & $a=\log v$, $v\in\Z_{>0}$\\
\addlinespace[4pt]
Non-entropic & $F_+^*=\varnothing$
& \multicolumn{2}{@{\hskip\tabcolsep}l@{}}{$F^*=\{(0,b):b\ge0\}$}\\
\midrule
\multicolumn{4}{@{}l@{}}{\textbf{Both ranks at least two}\quad $F=\langle M_1,M_2\rangle$ \quad (Theorem~\ref{cor:classification})}\\
\multicolumn{4}{@{}l@{}}{$S_v=\{(a,b)\in\R_{\ge0}^2:a+b=\log v\}$,\quad $L_F=\bigcup_{v\ge1}S_v$}\\
\addlinespace[3pt]
I. Off-line & $\TT$ holds after ordering the rays, and $\chi_{M_i}\ne\{1\}$ for $i=1,2$
& \multicolumn{2}{@{\hskip\tabcolsep}l@{}}{$\displaystyle F^*=\left\{\left(\log u,\frac{\log v}{u}\right):\begin{array}{l}u\in\chi_{M_1}\\[-2pt]v\in\chi_{M_2}\end{array}\right\}$}\\
\addlinespace[5pt]
II. Segment & $F^*\subseteq L_F$ and some $F^*\cap S_v$ contains a nondegenerate segment
& $\displaystyle\bigcup_{v\in\chi_N} S_v$ & $L_F$\\
\addlinespace[4pt]
III. Discrete & $F_+^*\ne\varnothing$, $F^*\subseteq L_F$ and every $F^*\cap S_v$ is finite
& $F_{I,0}$ in~\eqref{eq:I0}
& $L_F$, with refinements in Section~\ref{sec:C}\\
\addlinespace[4pt]
IV. Non-entropic & $F_+^*=\varnothing$
& \multicolumn{2}{@{\hskip\tabcolsep}l@{}}{The two axis sections in~\eqref{eq:axes}}\\
\bottomrule
\end{tabular}
\par\smallskip
In the first panel, $B$ and $\alpha$ are the nonloop sets of $M$ and $U_{1,k}^{\alpha,n}$, respectively.
Condition $\TT$ in~\eqref{eq:T} means that all nonloops of $M_2$ lie in one parallel class of $M_1$.
In Type II, we order the matroids so that $M_2$ is an elementary quotient of $M_1$.
The corresponding extension $N$ satisfies $N\setminus e=M_1$ and $N/e=M_2$.
The Type II bounds hold for every such quotient pair spanning a two-dimensional face. If $\chi_N\ne\{1\}$, they imply that the face is of Type II (Theorem~\ref{thm:B}).
\end{minipage}
\par

\section{Preliminaries}\label{sec:formulation}
\subsection{Notation and matroids}
We write $\Z_{>0}$ and $\Z_{\ge0}$ for the positive and nonnegative integers, respectively, and $\mathbb Z_v=\Z/v\Z$.
In set arguments, $i$, $ij$, and strings such as $123$ stand for $\{i\}$, $\{i,j\}$, and $\{1,2,3\}$.
We write $\sqcup$ for disjoint union and $\ind\{E\}$ for the indicator of $E$.
Bold letters denote rank or entropy vectors.

For random variables $U,V$, let $p_U$ and $p_{UV}$ denote their marginal and joint probability mass functions.
We write $U\perp V$ for independence and $\operatorname{supp}(U)=\{u:p_U(u)>0\}$ for the support of $U$.
In particular, $\mathsf X_i=\operatorname{supp}(X_i)$.
We abbreviate $\Pr(X_A=x_A)$ to $p(x_A)$ and, when $p(x_B)>0$, write $p(x_A\mid x_B)$ for the conditional probability.
A tuple is \emph{supported} if it has positive probability.

A polymatroid $\bh$ is \emph{normalized} if $\bh(\varnothing)=0$ and \emph{integer} if all its values are integers.
A \emph{matroid} $M=(N_n,\br_M)$ is a normalized integer polymatroid with $\br_M(A)\le |A|$ for every $A\subseteq N_n$.
We distinguish the rank function $\br_M$ from the rank $r_M=\br_M(N_n)$ of the matroid.
A set $A$ is \emph{independent} if $\br_M(A)=|A|$ and \emph{spanning} if $\br_M(A)=r_M$.
A \emph{basis} is an independent spanning set.
Two bases are adjacent if they differ by one element. Successive basis exchanges connect any two bases.

The uniform matroid $U_{k,n}$ has rank function $A\mapsto\min\{k,|A|\}$.
For $\alpha\subseteq N_n$ of size $d$ and $0\le k\le d$, we write $U_{k,d}^{\alpha,n}$ for the matroid with rank function $A\mapsto\min\{k,|A\cap\alpha|\}$.
We omit $n$ when the ground set is clear.

An element $i$ is a \emph{loop} if $\br_M(i)=0$. We denote the set of loops by $L(M)$.
Distinct nonloops $i,j$ are \emph{parallel} if $\br_M(ij)=1$.
A parallel class is a maximal rank-one set of nonloops.
Simplifying a matroid deletes its loops and retains one representative of each parallel class.
A \emph{circuit} is a minimal dependent set. We denote the family of circuits by $\mathcal C(M)$ and call a three-element circuit a \emph{triangle}.
A matroid is \emph{connected} if every two distinct elements belong to a common circuit.

For matroids $M_1,M_2$ on disjoint nonempty sets $A_1,A_2$, the \emph{direct sum} $M=M_1\oplus M_2$ has ground set $A_1\sqcup A_2$ and rank function
\[
\br_M(A)=\br_{M_1}(A\cap A_1)+\br_{M_2}(A\cap A_2),\qquad A\subseteq A_1\cup A_2.
\]

We say that a ray \emph{contains} $M$ if it contains $\br_M$.
A nonzero matroid lies on an extreme ray of $\Gamma_n$ if and only if its restriction to the nonloops is connected~\cite[Sec.~V-A]{VOA}.

The restriction $M|_A$ keeps the ranks of all subsets of $A$.
Deleting $e$ gives $M\setminus e=M|_{N_n\setminus\{e\}}$, and contracting $e$ gives the matroid $M/e$ with ranks $\br_{M/e}(A)=\br_M(A\cup\{e\})-\br_M(e)$.
A \emph{minor} is obtained by a sequence of deletions and contractions.
An element is a \emph{coloop} if deleting it lowers the rank.
The cycle matroid of a graph has the edges as its ground set and the forests as its independent sets.

A matroid $M$ is \emph{representable} over the finite field $\mathbb F_q$ if there are vectors $\mathbf u_i\in\mathbb F_q^d$ such that $\br_M(A)=\dim\Span\{\mathbf u_i:i\in A\}$ for every $A$.
If $Z$ is uniform on $\mathbb F_q^d$, then $(Z^\top\mathbf u_i:i\in N_n)$ characterizes $(\log q)\br_M$.
In particular, every rank-two matroid with $k$ parallel classes is representable over any $\mathbb F_q$ with $q+1\ge k$.
Choose a distinct direction in $\mathbb F_q^2$ for each class and the zero vector for each loop.

\subsection{Polyhedral cones and face coordinates}
A polyhedral cone is the intersection of finitely many closed halfspaces whose boundary hyperplanes pass through the origin.
A \emph{face} of such a cone is its intersection with a supporting hyperplane, or the cone itself.
Dimension refers to the dimension of the linear span.
A one-dimensional face is an \emph{extreme ray}, and a face of codimension one in the span of the cone is a \emph{facet}.
Every face of $\Gamma_n$ is both the conical hull of its extreme rays and the intersection of the facets that contain it.
In particular, the smallest face containing two rays is determined by the facet inequalities that are \emph{tight} (hold with equality) on both.

Write $iK=K\cup\{i\}$ and $ijK=K\cup\{i,j\}$. For a polymatroid $\bh$, put
\begin{align}
\bh(i\mid K)&=\bh(iK)-\bh(K),\notag\\
\bh(i;j\mid K)&=\bh(iK)+\bh(jK)-\bh(K)-\bh(ijK).\label{eq:information}
\end{align}
For an entropy function these quantities are the conditional entropy and conditional mutual information, respectively.
For arbitrary subsets we use
\[
\bh(A;B\mid K)=\bh(A\cup K)+\bh(B\cup K)-\bh(K)-\bh(A\cup B\cup K),
\]
and abbreviate $\bh(A;B)=\bh(A;B\mid\varnothing)$. The elemental inequalities
\begin{equation}\label{eq:elemental}
\bh(i\mid N_n\setminus\{i\})\ge0,\qquad
\bh(i;j\mid K)\ge0\quad(i\ne j,\ K\subseteq N_n\setminus\{i,j\})
\end{equation}
together with $\bh(\varnothing)\ge0$ are equivalent to~\eqref{eq:gamma}.
Each inequality in~\eqref{eq:elemental} defines a facet of $\Gamma_n$~\cite{PartI,PartII}.
We denote the corresponding facets by $F(i)$ and $F(i;j\mid K)$, respectively.

Contraction by $B\subseteq N_n$ gives the polymatroid $(\bh/B)(A)=\bh(A\cup B)-\bh(B)$ on $N_n\setminus B$.
For an entropy function, $(\bh/B)(A)=H(X_A\mid X_B)$.

A normalized polymatroid is \emph{modular} if $\bh(A)=\sum_{i\in A}\bh(i)$ for all $A$, and \emph{tight} if $\bh(i\mid N_n\setminus\{i\})=0$ for every $i$.
Every extreme ray of the normalized cone is either modular or tight.
The modular extreme rays are generated by the singleton matroids $U_{1,1}^{i,n}$~\cite[Section III]{EntropyConvolution}.

\begin{definition}\label{def:facecoords}
Let $M_1,M_2$ be matroids on $N_n$, with rank functions $\br_i=\br_{M_i}$ and ranks $r_i=r_{M_i}$ for $i=1,2$.
Suppose that $\br_1,\br_2$ generate distinct extreme rays of $\Gamma_n$.
If their conical hull is a face, we call it a \emph{two-dimensional matroidal face} and say that $M_1,M_2$ span it.
In this case
\begin{equation}\label{eq:F}
F=\langle M_1,M_2\rangle=\{a\br_1+b\br_2:a,b\ge0\},\qquad
\Lin F=\{a\br_1+b\br_2:a,b\in\R\}.
\end{equation}
Since each $\br_i$ has a singleton entry equal to one, it is the smallest nonzero integer vector on its ray.
The ordered basis $(\br_1,\br_2)$ therefore fixes the scale of both coefficients.
In these coordinates, the entropy region and its part in the relative interior are
\[
 F^*=\{(a,b)\in\R_{\ge0}^2:a\br_1+b\br_2\in\Gamma_n^*\},
 \qquad F_+^*=F^*\cap\R_{>0}^2.
\]
\end{definition}

We use $\langle P,Q\rangle$ for a conical hull even when we have yet to establish the face property.
Restricting both rank functions to a subset preserves the coefficients in a given expression, although the restricted rank functions may become linearly dependent.
This observation allows us to derive necessary conditions on $(a,b)$ from smaller ground sets.

A permutation $\pi$ acts on a matroid by $\br_{\pi M}(A)=\br_M(\pi^{-1}A)$.
Simultaneously relabeling the two matroids permutes the polymatroid inequalities and relabels the random variables in the same way.
It therefore preserves both the face property and the set of entropic coefficient pairs.
In particular, we may label any specified $k$-element nonloop set as $N_k$.

For $F_I,F_O\subseteq F$, we call $F_I$ an \emph{inner bound} and $F_O$ an \emph{outer bound} on $F^*$ if
\begin{equation}\label{eq:boundsmeaning}
F_I\subseteq F^*\subseteq F_O.
\end{equation}
These bounds need not be convex. When they coincide, they determine $F^*$ exactly.

\subsection{p-characteristic sets and orthogonal arrays}\label{sec:pchar}
For an integer polymatroid $P=(N_n,\br_P)$, define its \emph{probabilistically characteristic set}, or \emph{p-characteristic set}, by
\begin{equation}\label{eq:chi}
\chi_P=\{v\in\Z:v\ge1,\ (\log v)\br_P\in\Gamma_n^*\}.\text{\footnotemark}
\end{equation}
\footnotetext{The definition in~\cite{VOA} starts at $v=2$. We include $1$ because constant random variables characterize the zero function.}
A matroid $M$ on an extreme ray is \emph{non-entropic} if its ray contains no nonzero entropy function.
If $\br_M$ generates an extreme ray and $r_M\ge2$, every positive entropic multiple of $\br_M$ has the form $(\log v)\br_M$ for an integer $v\ge2$~\cite{VOA}.
Moreover, in any characterizing vector, each nonloop variable is uniform on $v$ values.
Thus a matroid on an extreme ray with $r_M\ge2$ is non-entropic exactly when $\chi_M=\{1\}$.

A \emph{variable-strength orthogonal array} $\operatorname{VOA}(M,v)$ has $v^{r_M}$ rows, one column for each element of $N_n$, and entries in $\Iv=\{0,\ldots,v-1\}$.
For every $A\subseteq N_n$, the projection onto the columns in $A$ has $v^{\br_M(A)}$ distinct rows, each with multiplicity $v^{r_M-\br_M(A)}$.
A uniformly sampled row therefore has entropy function $(\log v)\br_M$.
Such an array exists exactly when $v\in\chi_M$~\cite{VOA}.
For $v=1$ it has a single constant row.

\begin{lemma}[Independent addition {\cite[Lemma 15.3]{YeungBook}}]\label{lem:entropyadd}
If $\bh_1,\bh_2\in\Gamma_n^*$, then $\bh_1+\bh_2\in\Gamma_n^*$.
\end{lemma}
\begin{proof}
Choose independent random vectors $X_{N_n}$ and $Y_{N_n}$ characterizing the two functions.
The vector with coordinates $(X_i,Y_i)$ has entropy $H(X_A)+H(Y_A)$ on every subset $A$.
\end{proof}
In particular, $\chi_M$ is closed under multiplication, since $\log u+\log v=\log(uv)$.

\section{Faces Spanned by a Rank-One Matroid and an Arbitrary Matroid}\label{sec:rankone}
\subsection{Classification and bounds}\label{sec:r1classification}
Fix a nonempty set $\alpha\subseteq N_n$ and put $k=|\alpha|$.
The rank-one matroid $U_{1,k}^{\alpha,n}$ has nonloop set $\alpha$ and rank function
\[
\br_{U_{1,k}^{\alpha,n}}(A)=\ind\{A\cap\alpha\ne\varnothing\}.
\]
Suppose that $F=\langle M,U_{1,k}^{\alpha,n}\rangle$ is a two-dimensional face, and write $B=N_n\setminus L(M)$.
We use $a$ for the coefficient of $\br_M$ and $b$ for that of $\br_{U_{1,k}^{\alpha,n}}$.
The position of $\alpha$ relative to the circuits and parallel classes of $M$ will determine which restrictions we can place on $a$.

First suppose that $r_M=1$.
For arbitrary $a,b\ge0$, choose independent finite random variables $Y,Z$ with $H(Y)=a$ and $H(Z)=b$.
Let $X_i$ record $Y$ on $B$ and $Z$ on $\alpha$, recording both on the intersection and a constant outside the union.
Then
\[
 H(X_A)=a\,\ind\{A\cap B\ne\varnothing\}+b\,\ind\{A\cap\alpha\ne\varnothing\}.
\]
Thus $F^*=F$ when both matroids have rank one.

For arbitrary $M$, the same construction on the $b$-axis and the ray characterization in Section~\ref{sec:pchar} give
\begin{equation}\label{eq:r1axes}
 F^*\cap\{a=0\}=\{(0,b):b\ge0\},\qquad
 F^*\cap\{b=0\}=
 \begin{cases}
  \{(a,0):a\ge0\}, & r_M=1,\\
  \{(\log v,0):v\in\chi_M\}, & r_M\ge2.
 \end{cases}
\end{equation}

It remains to describe $F_+^*$.
Since the entire $b$-axis is entropic, Lemma~\ref{lem:entropyadd} implies that $(a,b)\in F^*$ entails $(a,b+t)\in F^*$ for every $t\ge0$.
We therefore ask which vertical lines meet $F^*$ and how far down each line the region extends.

The Chen--Yeung bounds specify the possible vertical lines.
\begin{equation}\label{eq:r1cybounds}
\begin{aligned}
F_{I,\mathrm{CY}}&=\{(\log v,b):v\in\chi_M,\ b\ge0\},\\
F_{O,\mathrm{CY}}&=\{(\log v,b):v\in\Z_{>0},\ b\ge0\}.
\end{aligned}
\end{equation}
The inner inclusion $F_{I,\mathrm{CY}}\subseteq F^*$ holds for every face in this section by independent addition of the two axis points $(\log v,0)$ and $(0,b)$.
The outer inclusion will follow in the relevant cases from restrictions to circuits.

The Mat\'u\v s bounds specify a lower threshold for $b$.
For $a\ge0$, put $m(a)=\lceil 2^a\rceil$ and define
\begin{equation}\label{eq:r1mabounds}
\begin{aligned}
F_{I,\mathrm{Ma}}&=\{(a,b)\in\R_{\ge0}^2:m(a)\in\chi_M,\ a+b\ge\log m(a)\},\\
F_{O,\mathrm{Ma}}&=\{(a,b)\in\R_{\ge0}^2:a+b\ge\log m(a)\}.
\end{aligned}
\end{equation}
For $v\ge2$, the condition $m(a)=v$ is equivalent to $\log(v-1)<a\le\log v$.
At $a=0$ we have $m(0)=1\in\chi_M$, so both sets include the entire $b$-axis.

\Needspace{9\baselineskip}
\begin{definition}\label{def:r1types}
We classify $F=\langle M,U_{1,k}^{\alpha,n}\rangle$ by the following conditions.
\begin{enumerate}
\item $F$ is \emph{all-entropic} if $F_+^*=\R_{>0}^2$.
\item $F$ is of \emph{Mat\'u\v s type} if $\chi_M\ne\{1\}$ and $F_{I,\mathrm{Ma}}\subseteq F^*\subseteq F_{O,\mathrm{Ma}}$.
\item $F$ is of \emph{Chen--Yeung type} if $F_+^*\ne\varnothing$ and $F_{I,\mathrm{CY}}\subseteq F^*\subseteq F_{O,\mathrm{CY}}$.
\item $F$ is \emph{non-entropic} if $F_+^*=\varnothing$.
\end{enumerate}
\end{definition}
The terms \emph{all-entropic} and \emph{non-entropic} refer to the relative interior.
The axes always obey~\eqref{eq:r1axes}.
In particular, a non-entropic face must have $\chi_M=\{1\}$, since any $v>1$ in $\chi_M$ gives an interior point $(\log v,b)$ for every $b>0$.
Its entropy region is therefore exactly the $b$-axis.

\begin{theorem}[Rank-one classification]\label{thm:r1classification}
Every two-dimensional matroidal face $F=\langle M,U_{1,k}^{\alpha,n}\rangle$ belongs to exactly one of the four types in Definition~\ref{def:r1types}.
\end{theorem}
The next theorem gives the criteria underlying this classification.
When $\chi_M=\{1\}$ and $B\nsubseteq\alpha$, it reduces the remaining question to the existence of an entropic point on one of a countable family of vertical lines.

\Needspace{5\baselineskip}
\begin{theorem}[Criteria for the four rank-one types]\label{thm:r1decision}
Let $F=\langle M,U_{1,k}^{\alpha,n}\rangle$ be a two-dimensional matroidal face and put $B=N_n\setminus L(M)$.
\begin{enumerate}[label=\textnormal{(\roman*)}]
\item Suppose $\chi_M\ne\{1\}$.
The face is all-entropic if $r_M=1$ or $B\subseteq\alpha$.
It is of Mat\'u\v s type if $r_M=2$ and $\alpha=B\setminus P$ for a parallel class $P$ of $M$.
In every other case it is of Chen--Yeung type.
\item Suppose $\chi_M=\{1\}$.
If $B\subseteq\alpha$, then $F$ is non-entropic.
If $B\nsubseteq\alpha$, every $(a,b)\in F_+^*$ satisfies $a=\log v$ for an integer $v\ge2$.
In this case $F$ is of Chen--Yeung type if some $(\log v,b)$ with $v\ge2$ and $b>0$ is entropic, and is non-entropic otherwise.
\end{enumerate}
\end{theorem}

\begin{example}\label{ex:r1}
Figure~\ref{fig:rankone} compares the two types that occur when $r_M=2$ and $B\nsubseteq\alpha$.
In the left column, the least admissible $b$ depends on $\lceil 2^a\rceil$ and the available array sizes.
In the right column, each entropic point lies on a vertical ray with $a=\log v$.
Adding one common loop to the degree-three examples in the first row gives cases of~\cite[Theorems IV-B.1 and IV-B.2]{PartI}.
The second row shows two degree-four faces~\cite[Theorems III-A.1 and III-A.2]{PartII}.
\par\smallskip\noindent\begin{minipage}{\linewidth}
\captionsetup{type=figure}\centering
\begin{tikzpicture}[x=1.43cm,y=1.43cm,font=\small,
    entropyline/.style={draw=bluept,line width=.85pt,line cap=round,line join=round},
    guideaxis/.style={draw=black!60,dash pattern=on 2pt off 1.65pt,line width=.42pt,->},
    continuation/.style={text=black!80,inner sep=0pt},
    panelname/.style={anchor=north,align=center,inner sep=0pt}]
  \definecolor{entropyfill}{RGB}{184,212,235}
  \pgfmathsetmacro{\viewlimit}{ln(7)/ln(2)}
  \def\panelaxes{%
    \draw[guideaxis] (0,0) -- (3.30,0) node[right,text=black] {$a$};
    \draw[entropyline,->] (0,0) -- (0,3.12) node[above,text=black] {$b$};
    \node[below left,inner sep=1.4pt] at (0,0) {$0$};
    \foreach \v in {2,...,7}{
      \pgfmathsetmacro{\xv}{ln(\v)/ln(2)}
      \draw[black!56,line width=.35pt] (\xv,0) -- ++(0,-.045);
      \node[rotate=58,anchor=east,font=\scriptsize,inner sep=1.45pt]
        at (\xv,-.07) {$\log \v$};
    }
    \node[continuation] at (1.42,3.00) {$\vdots$};
    \node[continuation] at (3.10,1.41) {$\cdots$};
    \fill[bluept] (0,0) circle[radius=1.55pt];
  }
  \def\markheight#1{%
    \pgfmathsetmacro{\yv}{ln(#1)/ln(2)}
    \fill[bluept] (0,\yv) circle[radius=1.65pt];
    \node[left,font=\scriptsize,inner sep=2.8pt] at (0,\yv) {$\log #1$};
  }
  \def\matusregion#1{%
    \path[fill=entropyfill] (0,\viewlimit)
      \foreach \u/\v in {#1}{
        -- ({ln(\u)/ln(2)},{ln(\v/\u)/ln(2)}) -- ({ln(\v)/ln(2)},0)
      }
      -- (\viewlimit,\viewlimit) -- cycle;
    \panelaxes
    \foreach \u/\v in {#1}{
      \pgfmathsetmacro{\leftx}{ln(\u)/ln(2)}
      \pgfmathsetmacro{\rightx}{ln(\v)/ln(2)}
      \pgfmathsetmacro{\jump}{\rightx-\leftx}
      \draw[entropyline] (\leftx,0) -- (\leftx,\jump) -- (\rightx,0);
      \fill[bluept] (\rightx,0) circle[radius=1.55pt];
    }
  }
  \def\rays#1#2{%
    \foreach \v in {#1}{
      \pgfmathsetmacro{\xv}{ln(\v)/ln(2)}
      \draw[entropyline] (\xv,#2) -- (\xv,\viewlimit);
      \fill[bluept] (\xv,#2) circle[radius=1.55pt];
    }
  }

  \begin{scope}
    \matusregion{1/2,2/3,3/4,4/5,5/6,6/7}
    \markheight{2}
    \node[panelname] at (1.42,-.65)
      {(a) $\langle U_{2,3},U_{1,2}^{12,3}\rangle$\\ Mat\'u\v s-type};
  \end{scope}
  \begin{scope}[shift={(4.70,0)}]
    \panelaxes
    \rays{2,...,7}{0}
    \node[panelname] at (1.42,-.65)
      {(b) $\langle U_{2,3},U_{1,1}^{1,3}\rangle$\\ Chen--Yeung-type};
  \end{scope}
  \begin{scope}[shift={(0,-4.60)}]
    \matusregion{1/3,3/4,4/5,5/7}
    \markheight{3}
    \node[panelname] at (1.42,-.65)
      {(c) $\langle U_{2,4},U_{1,3}^{123,4}\rangle$\\ Mat\'u\v s-type};
  \end{scope}
  \begin{scope}[shift={(4.70,-4.60)}]
    \panelaxes
    \rays{3,4,5,7}{0}
    \rays{2,6}{1}
    \markheight{2}
    \foreach \v in {2,6}{
      \draw[draw=bluept,fill=white,line width=.62pt]
        ({ln(\v)/ln(2)},0) circle[radius=1.65pt];
    }
    \node[panelname] at (1.42,-.65)
      {(d) $\langle U_{2,4},U_{1,2}^{12,4}\rangle$\\ Chen--Yeung-type};
  \end{scope}

  \node[anchor=north,inner sep=0pt,font=\footnotesize] at ([yshift=-7pt]current bounding box.south) {%
    \tikz[baseline=-.55ex]{\fill[entropyfill] (0,0) rectangle (.36,.19);}
    Entropic region\hspace{1.4em}%
    \tikz[baseline=-.55ex]{\draw[entropyline] (0,0)--(.38,0);}
    Entropic ray or boundary\hspace{1.4em}%
    \tikz[baseline=-.55ex]{\fill[bluept] (0,0) circle[radius=1.55pt];}
    Entropic polymatroid};
\end{tikzpicture}
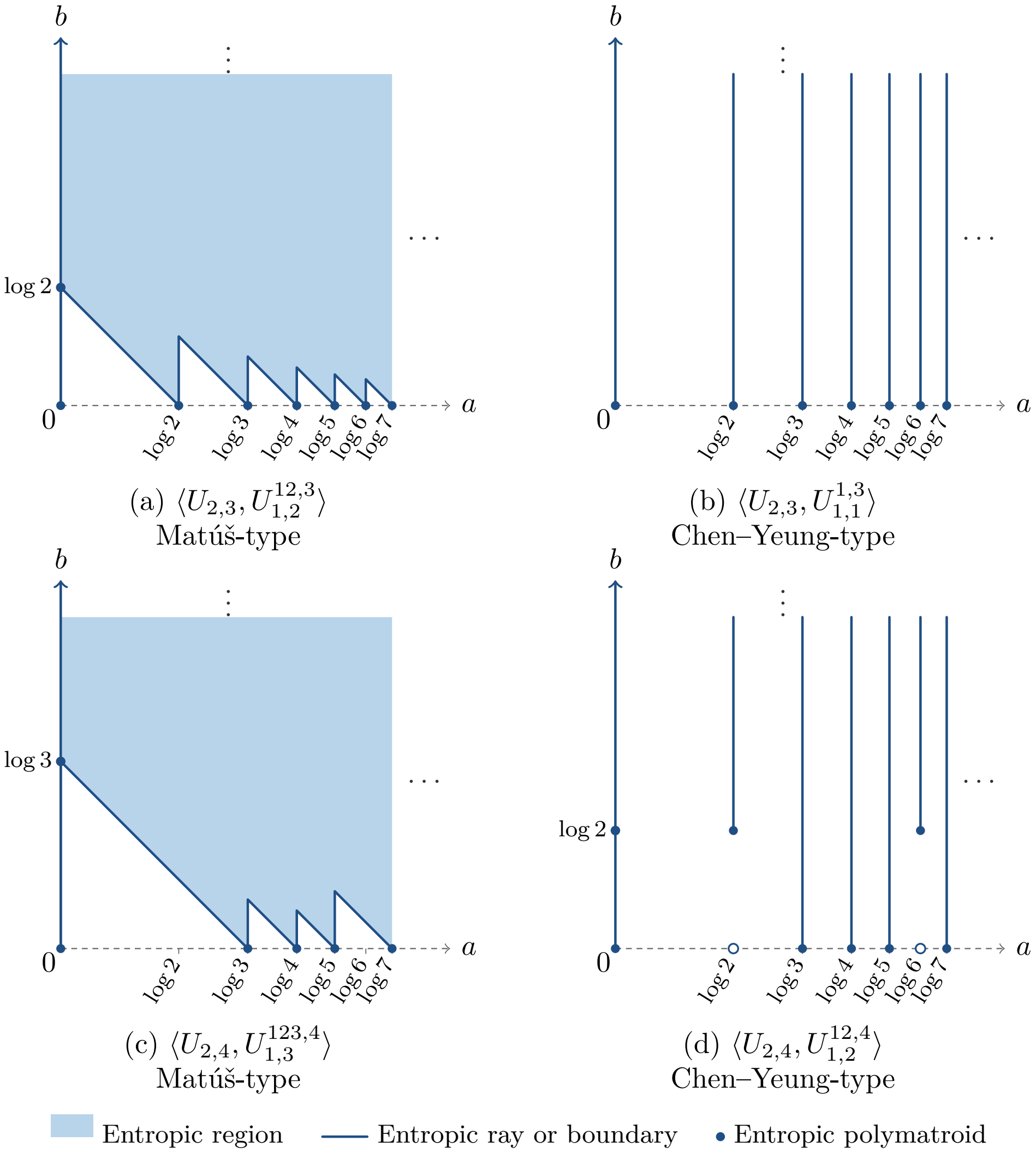
\caption{Entropy regions for $0\le a,b\le\log7$. The sloping edges meet the $a$-axis at $\log2,\ldots,\log7$ in (a) and at $\log3,\log4,\log5,\log7$ in (c). In (b) every vertical ray starts on the $a$-axis. In (d) the rays at $a=\log2$ and $a=\log6$ start at $b=\log2$. Open circles mark the excluded endpoints.}\label{fig:rankone}
\end{minipage}
\end{example}

\Needspace{11\baselineskip}
\subsection{The role of the nonloop set}\label{sec:r1small}
We begin with $|\alpha|=1,2$. In these cases a circuit often suffices to force $a=\log v$.
We then examine the two configurations in which $a$ can vary over an interval.

\subsubsection{One or two nonloops}
For a singleton $\alpha$, the two extreme rays always span a face.

\begin{proposition}\label{prop:singleton-face}
Let $r_M\ge2$ and suppose $\br_M$ generates an extreme ray of $\Gamma_n$.
Label any element of $N_n$ as $1$. Then $\langle M,U_{1,1}^{1,n}\rangle$ is a two-dimensional face of $\Gamma_n$.
\end{proposition}
\begin{proof}
Let $G$ be the smallest face containing the two rays.
Both rank vectors are normalized, so $G$ lies in the normalized cone.
Since $r_M\ge2$, the ray of $M$ is tight by the dichotomy in Section~\ref{sec:formulation}.
We show that every extreme ray $R$ of $G$ is one of the given rays.

If $R$ is modular, it is generated by $\br_{U_{1,1}^{j,n}}$ for some $j$.
For $j\ne1$, the facet $F(j)$ contains both given rays and hence $G$, whereas $\br_{U_{1,1}^{j,n}}(j\mid N_n\setminus\{j\})=1$.
Thus $j=1$.

If $R$ is tight, it belongs to every $F(i)$.
Every facet $F(i;j\mid K)$ containing $M$ also contains the modular matroid $U_{1,1}^{1,n}$ and hence $G$.
It follows that $R$ lies in every facet containing $M$.
Their intersection is the ray of $M$, so $R$ is that ray.
This proves the claim.
\end{proof}
The next observation converts equalities of marginal probabilities into a restriction on entropy.
\begin{lemma}\label{lem:uniform}
Suppose that $U,V$ are independent random variables with finite supports $\mathsf U,\mathsf V$, and that
\[
p_U(u)=p_V(v)\qquad\text{whenever }p_{UV}(u,v)>0.
\]
Then $|\mathsf U|=|\mathsf V|$, and $U,V$ are uniform on their respective supports.
\end{lemma}
\begin{proof}
Independence makes the joint support equal to $\mathsf U\times\mathsf V$.
Fixing $v$ shows that $p_U$ is constant, and fixing $u$ shows the same for $p_V$.
The two constants agree, so normalization gives $|\mathsf U|=|\mathsf V|$.
\end{proof}

\begin{lemma}\label{lem:r1singlecircuit}
For $n\ge3$, a polymatroid $(a,b)\in\langle U_{n-1,n},U_{1,1}^{1,n}\rangle$ is entropic if and only if $a=\log v$ for a positive integer $v$.
\end{lemma}
\begin{proof}
Let $X$ characterize $(a,b)$. We show that $X_2$ and $X_3$ are uniform.
The two rank functions give the equalities
\begin{align}
H(X_{N_n})&=H(X_{N_n\setminus\{i\}}),&&i\ne1,\label{eq:r1singleH}\\
H(X_{iK})+H(X_{jK})&=H(X_K)+H(X_{ijK}),&&|K|\le n-3,\ i,j\notin K,\ i\ne j.\notag
\end{align}
Fix $x\in\operatorname{supp}(X)$. The first equality expresses functional dependence, and the second expresses conditional independence. At $x$ they give
\begin{align}
p(x)&=p(x_{N_n\setminus\{i\}}),&&i\ne1,\label{eq:r1singlep}\\
p(x_{iK})p(x_{jK})&=p(x_K)p(x_{ijK}),&&|K|\le n-3,\ i,j\notin K,\ i\ne j.\notag
\end{align}
The second identity implies that every proper subfamily is independent.
Indeed, induction on $|S|$, with $K=S\setminus\{i,j\}$ for distinct $i,j\in S$, gives
\[
p(x_S)=\prod_{i\in S}p(x_i),\qquad\varnothing\ne S\subsetneq N_n.
\]
Using this factorization after omitting either $2$ or $3$, we obtain
\begin{align*}
p(x)&=p(x_{N_n\setminus\{2\}})=p(x_1)p(x_3)\prod_{\ell=4}^n p(x_\ell),\\
p(x)&=p(x_{N_n\setminus\{3\}})=p(x_1)p(x_2)\prod_{\ell=4}^n p(x_\ell).
\end{align*}
Cancelling common positive factors gives $p(x_2)=p(x_3)$.
Since $X_2\perp X_3$, Lemma~\ref{lem:uniform} implies that $X_2$ is uniform on some $v$ values.
Thus $a=H(X_2)=\log v$.

Conversely, take $n-1$ independent uniform random variables on $\mathbb Z_v$ and let the last coordinate be their sum.
Any $n-1$ coordinates are independent and determine the remaining one.
This vector characterizes $(\log v)\br_{U_{n-1,n}}$.
Adding an independent variable of entropy $b$ to coordinate $1$ gives the desired pair.
\end{proof}
\begin{proposition}\label{prop:singletonbounds}
Under the hypotheses of Proposition~\ref{prop:singleton-face}, the face $F=\langle M,U_{1,1}^{1,n}\rangle$ satisfies
\begin{equation}\label{eq:singletonbounds}F_{I,\mathrm{CY}}\subseteq F^*\subseteq F_{O,\mathrm{CY}}.\end{equation}
If $\chi_M\ne\{1\}$, this face is of Chen--Yeung type.
\end{proposition}
\begin{proof}
Only the outer bound needs proof.
If $1$ is a loop of $M$, choose two independent nonloops.
Connectedness on the nonloops gives a circuit $C$ containing them.
Then $|C|\ge3$ and $1\notin C$, so restriction to $C$ gives $a\br_{U_{|C|-1,|C|}}$.
The ray characterization forces $a=\log v$.

If $1$ is a nonloop, choose $i$ independent of $1$ and take a circuit through $1,i$.
The restriction now has the form in Lemma~\ref{lem:r1singlecircuit}, which again gives $a=\log v$.
\end{proof}
\begin{lemma}\label{lem:r1middlecircuit}
For $n\ge4$ and $1<k<n-1$, a polymatroid $(a,b)\in\langle U_{n-1,n},U_{1,k}^{N_k,n}\rangle$ is entropic if and only if $a=\log v$ for a positive integer $v$.
\end{lemma}
\begin{proof}
Suppose that $X$ characterizes $(a,b)$ and fix a supported tuple $x$.
We compare the last two coordinates, both outside $N_k$.
The relevant entropy equalities and their pointwise forms are
\begin{align}
H(X_{N_n})&=H(X_{N_n\setminus\{i\}}),&p(x)&=p(x_{N_n\setminus\{i\}}),\quad i\in N_n,\label{eq:r1middledep}\\
H(X_{iK})+H(X_{jK})&=H(X_K)+H(X_{ijK}),&p(x_{iK})p(x_{jK})&=p(x_K)p(x_{ijK}).\label{eq:r1middleci}
\end{align}
Here~\eqref{eq:r1middleci} holds for distinct $i,j\notin K$ with $|K|\le n-3$ whenever $K$ meets $N_k$ or at least one of $i,j$ lies outside $N_k$.
Put $u=n-1$, $t=n$, and $B_0=N_n\setminus\{u,t\}$.
By~\eqref{eq:r1middledep},
\[p(x_{B_0\cup\{u\}})=p(x)=p(x_{B_0\cup\{t\}}).\]
We remove the indices other than $1$ from $B_0$ one at a time, preserving this equality.
Indeed, suppose $p(x_{B\cup\{u\}})=p(x_{B\cup\{t\}})$ for $1\in B\subseteq B_0$.
Choose $w\in B\setminus\{1\}$, if possible, and put $L=B\setminus\{w\}$.
Since $1\in L$, applying~\eqref{eq:r1middleci} twice gives
\[
p(x_B)p(x_{L\cup\{u\}})=p(x_L)p(x_{B\cup\{u\}}),\qquad
p(x_B)p(x_{L\cup\{t\}})=p(x_L)p(x_{B\cup\{t\}}).
\]
Cancellation gives the same equality with $L$ in place of $B$.
Iterating down to $\{1\}$ and using~\eqref{eq:r1middleci} with $K=\varnothing$ yields
\[
p(x_{1(n-1)})=p(x_{1n}),\qquad
p(x_{1(n-1)})=p(x_1)p(x_{n-1}),\quad p(x_{1n})=p(x_1)p(x_n).
\]
It follows that $p(x_{n-1})=p(x_n)$.
These variables are independent, so Lemma~\ref{lem:uniform} gives $a=H(X_n)=\log v$.
For the converse, use the circuit construction in Lemma~\ref{lem:r1singlecircuit} and add the same independent variable of entropy $b$ to all coordinates in $N_k$.
\end{proof}
\begin{proposition}\label{prop:two-support}
Let $F=\langle M,U_{1,2}^{12,n}\rangle$ be a two-dimensional matroidal face with $r_M\ge2$ and $\chi_M\ne\{1\}$.
The face is of Mat\'u\v s type if and only if $r_M=2$ and there is a triangle $\{1,2,i\}$ such that every other nonloop is parallel to $i$.
In all other cases it is of Chen--Yeung type.
\end{proposition}
\begin{proof}
If either of $1,2$ is a loop of $M$, delete that loop.
If they are parallel in $M$, delete one of them.
Either deletion leaves $M$ connected on its nonloops and reduces the rank-one nonloop set to a singleton.
Proposition~\ref{prop:singletonbounds} then gives the Chen--Yeung outer bound.

Suppose now that $\br_M(12)=2$.
If $r_M>2$, there is a circuit $C$ with $|C|\ge4$.
Indeed, take independent $x,y,z$ and use connectedness to find circuits through $x,y$ and $x,z$.
If both are triangles, their union has rank three. Removing $x$ leaves a four-element circuit, since any three remaining elements span the union.
Now $|C\cap\{1,2\}|$ is zero, one, or two.
The ray characterization, Lemma~\ref{lem:r1singlecircuit}, and Lemma~\ref{lem:r1middlecircuit}, respectively, give $a=\log v$.

If $r_M=2$, choose a triangle $\{1,2,i\}$.
When every other nonloop is parallel to $i$, deleting common loops and identifying duplicate coordinates reduces the problem to $\langle U_{2,3},U_{1,2}^{12,3}\rangle$.
Mat\'u\v s's characterization~\cite{Matus2006} gives
\begin{equation}\label{eq:two-support-matus}F^*=\{(a,b):a,b\ge0,\ a+b\ge\log\lceil2^a\rceil\}.\end{equation}
Otherwise choose a nonloop $j$ outside the triangle that is not parallel to $i$.
Interchanging $1,2$ if necessary, we may assume that $j$ is not parallel to $2$.
Then $\{2,i,j\}$ is a triangle meeting $\alpha$ only at $2$, so Lemma~\ref{lem:r1singlecircuit} gives the Chen--Yeung outer bound.
In each Chen--Yeung case, the inner bound in~\eqref{eq:r1cybounds} contains an interior point because $\chi_M\ne\{1\}$.
\end{proof}

\subsubsection{Nested nonloop sets}
When $B\subseteq\alpha$, an entropic point on the ray of $M$ with $a>0$ suffices to fill the relative interior of $F$.

\begin{proposition}[The all-entropic face]\label{prop:r1all}
Let $F=\langle M,U_{1,k}^{\alpha,n}\rangle$ be a two-dimensional matroidal face with $r_M\ge2$ and $\chi_M\ne\{1\}$.
If $B\subseteq\alpha$, then $F_+^*=\R_{>0}^2$. The axes are given by~\eqref{eq:r1axes}.
\end{proposition}
\begin{proof}
Fix $a,b>0$ and choose $v>1$ in $\chi_M$.
Outside $\alpha$ both matroids have only loops.
On $\alpha$, apply Csirmaz's scaling lemma~\cite[Lemma 6]{CsirmazExplore} to the restriction of $(\log v)\br_M$, with scale factor $a/\log v$ and coefficient $b$ on the full-support rank-one matroid.
Restoring the omitted coordinates as constants gives the required entropy function.
\end{proof}

\begin{lemma}\label{lem:r1recover}
Suppose $r_M\ge3$, $\br_M$ generates an extreme ray, and $B\subseteq\alpha$.
If some $(a,b)\in\langle M,U_{1,k}^{\alpha,n}\rangle$ with $a,b>0$ is entropic, then $\chi_M$ contains an integer $v\ge2$.
\end{lemma}
\begin{proof}
Delete the common loops and relabel so that $\alpha=N_n$.
Let $X$ characterize $(a,b)$.
We first find a random variable $W$ of entropy $b$ that every $X_i$ determines.
If $\ell$ is a loop of $M$, take $W=X_\ell$.
Then $H(W)=b$ and $H(X_i,W)=H(X_i)$ for every $i$.

Suppose instead that $M$ is loopless, and let $D$ be a basis. For every nonempty $A\subseteq D$, $H(X_A)=a|A|+b$. Hence, for distinct $i,j,k\in D$,
\[
I(X_i;X_k\mid X_j)=I(X_j;X_k\mid X_i)=I(X_i;X_j\mid X_k)=0,\qquad I(X_i;X_j)=b.
\]
Fix $i,j\in D$.
In the bipartite graph on $\mathsf X_i$ and $\mathsf X_j$ with edges given by the positive pairs, let $W_D$ be the component containing $(X_i,X_j)$.
For any $k\in D\setminus\{i,j\}$, the first two conditional independences imply that the conditional law of $X_k$ given an edge depends only on its component.
If the same $x_k$ occurred in two components, $X_i\perp X_j\mid X_k$ would give an edge joining them.
Hence $X_k$ determines $W_D$.
Moreover, $X_k$ is independent of $(X_i,X_j)$ given $W_D$.
Thus the law of $(X_i,X_j)$ within a component equals the product law given any $x_k$ in it.
Thus $X_i\perp X_j\mid W_D$, and
\[H(W_D)=I(X_i;X_j)=b,\qquad H(W_D\mid X_e)=0\quad(e\in D).\]

To pass from a basis to the whole matroid, consider adjacent bases $D,D'$.
They share at least two elements $p,q$.
Both $W_D$ and $W_{D'}$ are common functions of $X_p,X_q$, with entropy $b=I(X_p;X_q)$.
Their joint entropy is also at most $I(X_p;X_q)$ by data processing.
They therefore determine each other.
Basis exchange connects all bases, and every nonloop belongs to a basis.
Thus we may use a single $W$ for all coordinates.

In either case, conditioning on $W$ removes the rank-one contribution.
For $w$ with $p_W(w)>0$, let $\bh_w(A)=H(X_A\mid W=w)$.
Then
\[
H(X_A\mid W)=a\br_M(A),\qquad
a\br_M=\sum_{w:p_W(w)>0}p_W(w)\bh_w.
\]
Each $\bh_w$ is entropic, and extremality forces each nonzero summand onto the ray of $M$.
At least one is nonzero because $a>0$.
The ray characterization gives $\bh_w=(\log v)\br_M$ for such a $w$ and some integer $v\ge2$.
Restoring the common loops leaves this conclusion unchanged.
\end{proof}

\subsubsection{Omitting one parallel class}
Suppose that $r_M=2$ and $\alpha=B\setminus P$ for a parallel class $P$ of $M$.
The outer bound comes from a single triangle, while the inner bound uses an array for all of $M$.

The triangle in Figure~\ref{fig:rankone}(a) gives the basic case~\cite{Matus2006}.
\begin{equation}\label{eq:r1matus-exact}
F=\langle U_{2,3},U_{1,2}^{12,3}\rangle,\qquad F^*=F_{O,\mathrm{Ma}}.
\end{equation}
Here $a=H(X_3)$.
To see why the bound is attainable, take $v=\lceil2^a\rceil$, so $a\le\log v\le a+b$ for every pair in $F_{O,\mathrm{Ma}}$.
Choose $Z$ on $\mathbb Z_v$ with $H(Z)=a$ and an independent uniform $Y$ on $\mathbb Z_v$.
Then the vector
\[
X_1=Y,\qquad X_2=Y+Z,\qquad X_3=Z
\]
has coefficients $(a,\log v-a)$.
Adding a common independent variable of entropy $a+b-\log v$ to coordinates $1,2$ gives $(a,b)$.

\begin{proposition}\label{prop:r1matus}
Let $F=\langle M,U_{1,k}^{\alpha,n}\rangle$ be a two-dimensional matroidal face.
If $r_M=2$ and $\alpha=B\setminus P$ for a parallel class $P$ of $M$, then
\begin{equation}\label{eq:r1matus-general}
F_{I,\mathrm{Ma}}\subseteq F^*\subseteq F_{O,\mathrm{Ma}}.
\end{equation}
In particular, $F$ is of Mat\'u\v s type.
\end{proposition}
\begin{proof}
Connectedness on the nonloops implies that $M$ has at least three parallel classes.
Take $e\in P$ and choose $i,j\in\alpha$ in distinct classes.
Restriction to $\{e,i,j\}$ gives~\eqref{eq:r1matus-exact}, proving the outer bound.

For the inner bound, take $(a,b)\in F_{I,\mathrm{Ma}}$ and put $v=\lceil2^a\rceil\in\chi_M$.
The case $v=1$ is the $b$-axis, so assume $v\ge2$.
Choose a distribution $p_Z$ on $\Iv$ with entropy $a$.
Such a distribution exists by continuity along the line from a point mass to the uniform distribution.
Sample a row of a $\operatorname{VOA}(M,v)$ by first choosing its $e$-entry $z$ with probability $p_Z(z)$, then choosing uniformly among the $v$ rows with that entry.

Let $X_{N_n}$ denote the sampled row.
Every column in $P$ determines $Z$ and is determined by $Z$.
Each column in $\alpha$ is uniform and independent of $Z$, since its projection with column $e$ contains every ordered pair exactly once.
Every rank-two projection determines the entire row, whose entropy is $a+\log v$.
These observations give
\[
H(X_A)=a\br_M(A)+(\log v-a)\br_{U_{1,k}^{\alpha,n}}(A)
\quad(A\subseteq N_n).
\]
Since $b\ge\log v-a$, independent addition on the $b$-axis gives $(a,b)$.
Finally, representability over a sufficiently large finite field gives $\chi_M\ne\{1\}$.
\end{proof}
For the face $\langle U_{2,4},U_{1,3}^{123,4}\rangle$ in Figure~\ref{fig:rankone}(c), $\chi_{U_{2,4}}=\vv\setminus\{2,6\}$.
The exact characterization in~\cite[Theorem III-A.1]{PartII} uses the least $v\in\chi_{U_{2,4}}$ with $v\ge2^a$.
The pair $(a,b)$ is entropic if and only if $a+b\ge\log v$.
This explains the missing intercepts at $\log2$ and $\log6$.

\Needspace{8\baselineskip}
\subsection{Circuit restrictions and the rank-one classification}\label{sec:r1non}
Suppose $r_M\ge2$.
For a circuit $C$ with $|C|\ge3$, put $k_C=|C\cap\alpha|$.
The restriction $M|_C$ is $U_{|C|-1,|C|}$. The second restriction has $k_C$ nonloops and is the zero matroid when $k_C=0$.
Any entropic pair on $F$ remains entropic on this restriction with the same coefficients.
The table summarizes the restrictions on interior points. Its first row imposes no constraint on the original face.
\hypertarget{r1-circuit-table}{}
\begin{center}\small
\begin{tabular}{@{}ll@{}}\toprule
Circuit&Allowed coefficients on the restriction for $a,b>0$\\\midrule
$k_C=|C|$&All positive pairs\\
$|C|=3,\ k_C=2$&$a+b\ge\log\lceil2^a\rceil$\\
$k_C=0$ or $k_C=1$&$a=\log v$, $v\in\Z_{>0}$\\
$|C|\ge4,\ 1<k_C<|C|$&$a=\log v$, $v\in\Z_{>0}$\\\bottomrule
\end{tabular}\end{center}

For the first row, the binary construction in Lemma~\ref{lem:r1singlecircuit} makes $\br_{U_{|C|-1,|C|}}$ entropic.
Apply Csirmaz's scaling lemma~\cite[Lemma~6]{CsirmazExplore} on $C$ with scale factor $a$ and coefficient $b>0$ on $U_{1,|C|}$.
This gives every positive pair, whether or not the two restricted rays span a face.
The second follows from~\eqref{eq:r1matus-exact}.
The ray characterization and Lemmas~\ref{lem:r1singlecircuit} and~\ref{lem:r1middlecircuit} cover the remaining cases except $k_C=|C|-1$ with $|C|\ge4$.
Here only one element lies outside $\alpha$, so we cannot compare two outside variables as in Lemma~\ref{lem:r1middlecircuit}.
Instead, we compare tuples that share a coordinate in $\alpha$.
The following support graph argument also applies to two triangles sharing an element.

\begin{lemma}\label{lem:multipartite}
Let $X_1,\ldots,X_q$ be finite random variables with $q\ge3$.
Form the $q$-partite graph with parts $\{i\}\times\mathsf X_i$, joining $(i,x_i)$ to $(j,x_j)$ when $i\ne j$ and $p(x_i,x_j)>0$.
Suppose that for all distinct $i,j$,
\begin{equation}\label{eq:multipartiteCI}
H(X_{iK})+H(X_{jK})=H(X_K)+H(X_{ijK}),\qquad
\varnothing\ne K\subseteq N_q\setminus\{i,j\}.
\end{equation}
Then every connected component is complete $q$-partite.
If $p(x_1)=\cdots=p(x_q)$ for every supported tuple, then within each component all parts have equal size and all cliques of a given size have the same marginal probability.
\end{lemma}
\begin{proof}
Apply~\cite[Lemma 3]{PartI} to each triple of variables.
Two vertices with a common neighbor are adjacent if they belong to different parts, and have identical neighborhoods if they belong to the same part.
Consider a shortest path between vertices in different parts.
If it has length at least two, examine its first three vertices.
If the first and third are in different parts, their edge shortens the path.
If they are in the same part, the path has length at least three, and the first vertex is adjacent to the fourth.
This also shortens the path.
Thus every two vertices in different parts of a component are adjacent.

Now assume the marginal probabilities agree on supported tuples.
Every edge extends to such a tuple, so all vertices in a component $D$ have a common marginal probability $c_D>0$.
With $D_i=D\cap(\{i\}\times\mathsf X_i)$, every tuple belongs to a single component, whence
\[
 |D_i|c_D=\Pr((i,X_i)\in D_i)=\Pr((j,X_j)\in D_j)=|D_j|c_D.
\]
Thus the parts have equal size.
Within $D$, the three-part result~\cite[Lemma 3]{PartI} gives equal probabilities for all edges among any three parts.
Overlapping triples give the same value for all edges in $D$.

For a clique indexed by $S$ with $|S|\ge3$, take $i,j\in S$ distinct and put $K=S\setminus\{i,j\}$.
Inductively, $p(x_K)>0$, so~\eqref{eq:multipartiteCI} yields
\[
 p(x_S)=\frac{p(x_{iK})p(x_{jK})}{p(x_K)}.
\]
By induction, the right-hand side is positive and depends only on $D$ and $|S|$.
\end{proof}
\begin{lemma}\label{lem:r1almostfull}
For $n\ge4$, a polymatroid $(a,b)\in\langle U_{n-1,n},U_{1,n-1}^{N_{n-1},n}\rangle$ is entropic if and only if $a=\log v$ for a positive integer $v$.
\end{lemma}
\begin{proof}
Let $X$ characterize $(a,b)$. We will prove that the sole outside variable $X_n$ is uniform.
The two rank functions give
\begin{align}
H(X_{N_n})&=H(X_{N_n\setminus\{i\}}),&&i\in N_n,\notag\\
H(X_{in})&=H(X_i)+H(X_n),&&i\ne n,\notag\\
H(X_{iK})+H(X_{jK})&=H(X_K)+H(X_{ijK}).\label{eq:r1almostH}
\end{align}
The last equality holds for distinct $i,j\notin K$ with $|K|\le n-3$ whenever $K$ meets $N_{n-1}$ or one of $i,j$ equals $n$.
For a supported tuple $x$ these equalities become
\begin{align}
p(x)&=p(x_{N_n\setminus\{i\}}),&&i\in N_n,\label{eq:r1almostdep}\\
p(x_{in})&=p(x_i)p(x_n),&&i\ne n,\label{eq:r1almostind}\\
p(x_{iK})p(x_{jK})&=p(x_K)p(x_{ijK}).\label{eq:r1almostci}
\end{align}
\emph{Pair probabilities.}
Fix distinct indices $u,t$ and put $B_0=N_n\setminus\{u,t\}$.
By~\eqref{eq:r1almostdep}, $p(x_{B_0\cup\{u\}})=p(x_{B_0\cup\{t\}})$.
Choose any $q\in B_0\setminus\{n\}$, which is possible since $n\ge4$.
As in Lemma~\ref{lem:r1middlecircuit}, we remove the other indices one at a time.
Indeed, if the equality holds for $B$ with $q\in B\subseteq B_0$, choose $w\in B\setminus\{q\}$ and set $L=B\setminus\{w\}$. Then
\[
p(x_B)p(x_{L\cup\{u\}})=p(x_L)p(x_{B\cup\{u\}}),\qquad
p(x_B)p(x_{L\cup\{t\}})=p(x_L)p(x_{B\cup\{t\}}).
\]
Both identities follow from~\eqref{eq:r1almostci} because $q\in L\cap N_{n-1}$.
Cancelling and iterating gives $p(x_{qu})=p(x_{qt})$.
Thus all pair probabilities with a fixed index $q\ne n$ agree.
The pairs $\{1,q\}$ link these equalities for different $q$, so all pair probabilities agree.
In particular, comparing the pairs $\{i,n\}$ in~\eqref{eq:r1almostind} gives
\begin{equation}\label{eq:r1almostmarg}
p(x_1)=\cdots=p(x_{n-1}).
\end{equation}
\emph{Full-tuple probabilities.}
We have $p(x_{1j})=p(x_1)p(x_n)$ for every $j\ne1$.
For larger sets $S$ containing $1$, choose distinct $i,j\in S\setminus\{1\}$ and put $K=S\setminus\{i,j\}$.
Induction on $|S|$ using~\eqref{eq:r1almostci} gives
\[
p(x_S)=p(x_1)p(x_n)^{|S|-1},\qquad 1\in S\subsetneq N_n.
\]
Taking $S=N_n\setminus\{2\}$ in this identity and using~\eqref{eq:r1almostdep}, we obtain
\begin{equation}\label{eq:r1almostfullp}
 p(x)=p(x_{N_n\setminus\{2\}})=p(x_1)p(x_n)^{n-2}.
\end{equation}

\emph{Uniformity.}
Fix $x_1$ and vary $x_n$.
For every $x_n'\in\mathsf X_n$, independence of $X_1$ and $X_n$ gives a supported tuple $x'$ with $x_1'=x_1$ and last coordinate $x_n'$.
By~\eqref{eq:r1almostH} and~\eqref{eq:r1almostmarg}, Lemma~\ref{lem:multipartite} applies to $X_1,\ldots,X_{n-1}$.
The two $(n-1)$-cliques share the vertex $(1,x_1)$, so their probabilities agree.
By~\eqref{eq:r1almostdep} with $i=n$, this gives $p(x)=p(x')$.
Equation~\eqref{eq:r1almostfullp} now implies $p(x_n)=p(x_n')$.
Hence $X_n$ is uniform and $a=H(X_n)=\log v$.
The converse follows from the circuit construction and independent addition.
\end{proof}
One configuration requires more than a single circuit.
Two triangles that meet at their only element outside $\alpha$ each give a Mat\'u\v s bound, yet together they force $a=\log v$.
To see this, define the matroid $M_1^{123,145}$ on $N_5$ by
\[
\br_{M_1^{123,145}}(A)=\begin{cases}2,&A=123\text{ or }A=145,\\\min\{3,|A|\},&\text{otherwise}.\end{cases}
\]
Its triangles $123$ and $145$ share element $1$, and we take $\alpha=2345$.
\begin{lemma}\label{lem:r1five}
For $F=\langle M_1^{123,145},U_{1,4}^{2345,5}\rangle$, the entropy region is
\begin{equation}\label{eq:r1five}
F^*=\{(\log v,b):v\in\Z_{>0},\ b\ge0\}.
\end{equation}
\end{lemma}
\begin{proof}
Let $X$ characterize $(a,b)$. Since $a=H(X_1)$, it suffices to prove that $X_1$ is uniform.
We follow the argument of Lemma~\ref{lem:r1almostfull}, using the two triangles to compare marginal probabilities.

The ranks give $H(X_{N_5})=H(X_{N_5\setminus\{i\}})$ for every $i$ and $X_1\perp X_i$ for $i=2,3,4,5$.
They also give $I(X_i;X_j\mid X_K)=0$ for distinct $i,j\notin K$ in the following three cases.
\begin{enumerate}
\item $K=\{k\}$, $k\ne1$, and $\{i,j,k\}\notin\{123,145\}$.
\item $|K|=2$, $K$ lies in one of the two triangles, and $\{i,j\}\notin\{23,45\}$.
\item $|K|=3$ and $K\notin\{123,145\}$.
\end{enumerate}
On a supported tuple $x$, these conditions give
\begin{align}
p(x)&=p(x_{N_5\setminus\{i\}}),&&i\in N_5,\label{eq:r1fivep}\\
p(x_1)p(x_i)&=p(x_{1i}),&&i=2,3,4,5,\label{eq:r1fiveind}\\
p(x_{iK})p(x_{jK})&=p(x_K)p(x_{ijK}),&&\text{in the three cases above}.\label{eq:r1fiveci}
\end{align}
\emph{From four coordinates to two.}
By~\eqref{eq:r1fivep}, every four-coordinate marginal at $x$ equals $p(x)$.
With $|K|=3$, both factors on the left of~\eqref{eq:r1fiveci} equal $p(x)$, so $p(x_K)=p(x)$ for every triple other than the two triangles.
In full,
\begin{align}\label{eq:r1fivetriples}
p(x_{124})=p(x_{125})=p(x_{134})=p(x_{135})\notag\\
=p(x_{234})=p(x_{235})=p(x_{245})=p(x_{345})=p(x).
\end{align}
For $|K|=2$, take $K$ to be a pair in a triangle, $i$ its third element, and $j$ outside that triangle.
Equations~\eqref{eq:r1fivep} and~\eqref{eq:r1fivetriples} cancel the two factors involving $j$, giving
\begin{align}\label{eq:r1fiveline}
p(x_{123})&=p(x_{12})=p(x_{13})=p(x_{23}),\notag\\
p(x_{145})&=p(x_{14})=p(x_{15})=p(x_{45}).
\end{align}
\emph{From pairs to singletons.}
For $K=\{2\}$, the three choices of $\{i,j\}\subseteq\{1,4,5\}$ in~\eqref{eq:r1fiveci} give
\begin{align*}
p(x_{12})p(x_{24})&=p(x_2)p(x),\\
p(x_{12})p(x_{25})&=p(x_2)p(x),\\
p(x_{24})p(x_{25})&=p(x_2)p(x).
\end{align*}
All factors are positive, so $p(x_{24})=p(x_{25})=p(x_{12})$ and $p(x_2)p(x)=p(x_{12})^2$.
Interchanging $2$ and $3$ and using~\eqref{eq:r1fiveline} gives $p(x_{34})=p(x_{35})=p(x_{12})$ and $p(x_3)p(x)=p(x_{12})^2$.
For $K=\{4\}$ we have
\[
p(x_{14})p(x_{24})=p(x_4)p(x),\qquad
p(x_{24})p(x_{34})=p(x_4)p(x).
\]
Hence $p(x_{14})=p(x_{12})$, and~\eqref{eq:r1fiveline} gives the same probability for $x_{15}$ and $x_{45}$.
Finally, using $(i,j,K)=(2,3,\{5\})$ gives $p(x_5)p(x)=p(x_{12})^2$.
We conclude that
\begin{equation}\label{eq:r1fiveequal}
p(x_2)=p(x_3)=p(x_4)=p(x_5)=\frac{p(x_{12})^2}{p(x)}.
\end{equation}
Combining~\eqref{eq:r1fiveequal} with $p(x_{12})=p(x_{13})=p(x_1)p(x_3)$ gives
\begin{equation}\label{eq:r1fivefull}
p(x)=p(x_{1234})=p(x_{134})=p(x_1)^2p(x_3).
\end{equation}
\emph{Uniformity and the converse.}
Fix $x_3$ and take any $x_1'\in\mathsf X_1$.
Since $X_1\perp X_3$, there is a supported tuple $x'$ with first coordinate $x_1'$ and $x_3'=x_3$.
Lemma~\ref{lem:multipartite} applies to $X_2,X_3,X_4$ by the singleton conditioning identities and~\eqref{eq:r1fiveequal}.
The triangles on $x_{234}$ and $x'_{234}$ share $(3,x_3)$, so their probabilities agree.
Equation~\eqref{eq:r1fivetriples} then gives $p(x)=p(x')$.
By~\eqref{eq:r1fivefull}, $p(x_1)=p(x_1')$.
Thus $X_1$ is uniform and $a=\log v$.

Conversely, $M_1^{123,145}$ is the cycle matroid of two triangles sharing an edge.
Assign independent uniform potentials in $\mathbb Z_v$ to the vertices and take their differences along oriented edges.
The differences on a forest are independent and uniform, and those on a spanning forest of any edge set determine all its differences.
This gives $(\log v)\br_{M_1^{123,145}}$. Independent addition on $\alpha$ supplies every $b\ge0$.
\end{proof}

\Needspace{4\baselineskip}
\begin{proof}[Proof of Theorem~\ref{thm:r1decision}]
When $r_M=1$, the construction in Section~\ref{sec:r1classification} gives $F^*=F$.
Assume henceforth that $r_M\ge2$.
We first determine what the circuit restrictions imply, and then use $\chi_M$ to decide whether the interior contains an entropy function.

\emph{All nonloops in $\alpha$.}
If $B\subseteq\alpha$ and $\chi_M\ne\{1\}$, Proposition~\ref{prop:r1all} makes $F$ all-entropic.
If $\chi_M=\{1\}$, then $r_M\ge3$ by representability in rank two.
Lemma~\ref{lem:r1recover} excludes every interior point, leaving only the $b$-axis.

\emph{At least one nonloop outside $\alpha$.}
Suppose $B\nsubseteq\alpha$.
Every nonloop belongs to a circuit of size at least three, since it lies in a circuit with a nonloop independent of it.
If any circuit occurs in the last two rows of the \hyperlink{r1-circuit-table}{circuit table}, its restriction gives the Chen--Yeung outer bound.
We may therefore assume that every circuit of size at least three meeting $B\setminus\alpha$ is a triangle with exactly one element outside $\alpha$.

Delete common loops.
For each parallel class $P$ of $M$, keep one representative of each nonempty part $P\cap\alpha$ and $P\setminus\alpha$.
Within each part the deleted coordinates are duplicates for both rank functions, or loops for the rank-one matroid and duplicates for $M$.
Deletion and duplication preserve the entropic coefficient pairs.
They also preserve the face property. The equalities $\bh(\ell)=\bh(\varnothing)$ for a common loop and $\bh(ij)=\bh(i)=\bh(j)$ for duplicates propagate to all subsets by submodularity.
They define a face isomorphic to the cone on the reduced ground set.

Two remaining nonloops outside $\alpha$ would be nonparallel, so a circuit through them would contradict our assumption.
Exactly one remains. Relabel it as $n$, using $N_n$ for the reduced ground set, so $\alpha=N_{n-1}$.
Choose a triangle $\{n,i,j\}$.
There are three cases.

\begin{enumerate}[label=\textnormal{(\arabic*)},leftmargin=2.1em]
\item \emph{There is a loop $\ell$ of $M$ in $\alpha$.}
Restrict to $(i,j,\ell,n)$ in that order.
The pair is $\langle U_{2,3}^{124,4},U_{1,3}^{123,4}\rangle$, which gives the Chen--Yeung outer bound by~\cite[Theorem IV-C.1]{PartI}.

\item \emph{$M$ is loopless and $r_M=2$.}
Let $P$ be the parallel class of $n$.
Suppose $P$ meets $\alpha$.
Consider the rank-one matroid with nonloop set $N_n\setminus P$.
It is tight because at least two parallel classes lie outside $P$.
Its conditional mutual information can be positive only for $i,j\notin P$ and $K\subseteq P$.
For $K=\varnothing$, the rank-one matroid on $\alpha$ has positive mutual information for this pair.
For $K\ne\varnothing$, the rank of $K$ in $M$ is one and both $i$ and $j$ raise it to two, so $\br_M(i;j\mid K)=1$.
The proposed ray therefore satisfies every common tight equality of the two given rays.
It is distinct from both, contradicting the face assumption.
Hence $P$ is disjoint from $\alpha$.
Before reduction the outside elements thus formed an entire parallel class, and Proposition~\ref{prop:r1matus} gives the Mat\'u\v s bounds.

\item \emph{$M$ is loopless and $r_M>2$.}
Choose $s$ such that $\br_M(\{n,i,j,s\})=3$.
A circuit through $n,s$ must be a triangle $\{n,s,t\}$ by our assumption.
It meets the first triangle only at $n$, and the union has rank three.
Every other triple spans the union, since two of its elements span one triangle and the third lies outside that triangle's closure.
The restriction is therefore the pair in Lemma~\ref{lem:r1five}, which gives the Chen--Yeung outer bound.
\end{enumerate}

\emph{Deciding the type.}
In all the cases giving the Chen--Yeung outer bound, the inner bound follows from independent addition.
If $\chi_M\ne\{1\}$, this inner bound meets the relative interior.
If $\chi_M=\{1\}$, the only possible interior points are $(\log v,b)$ with $v\ge2$ and $b>0$.
Existence of any such entropic pair gives Chen--Yeung type. Otherwise the face is non-entropic.

Finally, the four types are disjoint.
The Mat\'u\v s inner bound contains pairs for which $2^a$ is not an integer, while its outer bound excludes some positive pairs.
The Chen--Yeung outer bound requires $2^a$ to be an integer.
Both types have interior entropy functions by definition.
This proves the criteria and Theorem~\ref{thm:r1classification}.
\end{proof}

\Needspace{5\baselineskip}
\par\smallskip\noindent\textbf{The V\'amos matroid.}\quad
A linear information inequality can settle the existence question in Theorem~\ref{thm:r1decision}(ii).
If $\Lambda(\bh)\ge0$ holds for all entropy functions, $\Lambda(\br_M)<0$, and $\Lambda(\br_{U_{1,k}^{\alpha,n}})=0$, then no point with $a>0$ is entropic.
\Needspace{7\baselineskip}
Take $A_1=12,A_2=34,A_3=56,A_4=78$. The Zhang--Yeung inequality~\cite{ZhangYeung}, in the form of~\cite[Eq. (2)]{ZYMatroid}, states that every entropy function satisfies
\begin{align}\label{eq:ZYcertificate}
\Lambda(\bh):={}&\bh(A_3;A_4)+\bh(A_3;A_1\cup A_2)
+3\bh(A_1;A_2\mid A_3)\notag\\
&+\bh(A_1;A_2\mid A_4)-2\bh(A_1;A_2)\ge0.
\end{align}

\Needspace{5\baselineskip}
The V\'amos matroid $V_8$ on $N_8$ has ranks $\min\{4,|A|\}$ except on the five sets $1234$, $1256$, $1278$, $3456$, and $3478$, each of rank three.
By Proposition~\ref{prop:singleton-face}, $F=\langle V_8,U_{1,1}^{1,8}\rangle$ is a two-dimensional face.
Here $B=N_8$ and $\alpha=\{1\}$.
Substitution gives $\Lambda(\br_{V_8})=-1$ and $\Lambda(\br_{U_{1,1}^{1,8}})=0$.
Thus every entropic pair satisfies $-a\ge0$, and~\eqref{eq:r1axes} yields
\begin{equation}\label{eq:r1vamos}
F^*=\{(0,b):b\ge0\}.
\end{equation}

\clearpage
\section{Faces Spanned by Two Matroids of Rank at Least Two}\label{sec:main}
\subsection{Classification}\label{sec:highclassification}
Throughout this section $r_1,r_2\ge2$, where $\br_i$ and $r_i$ denote the rank function and rank of $M_i$.
For a two-dimensional matroidal face $F=\langle M_1,M_2\rangle$, the ray characterization places every entropic axis point on a line $a+b=\log v$ for some positive integer $v$.
We ask whether the same holds in the relative interior and how the entropic points are distributed along each line.
For $v\in\vv$, put
\begin{equation}\label{eq:lines}
\begin{gathered}
S_v=\{(a,b)\in\R_{\ge0}^2:a+b=\log v\},\qquad
L_F=\bigcup_{v\in\vv}S_v,\\
T_v=\{a:(a,\log v-a)\in F^*\}.
\end{gathered}
\end{equation}
Thus $T_v$ records the first coordinates of the entropic points on $S_v$.
We call $F^*\cap S_v$ the \emph{section at level $v$} and identify it with $T_v$.
At level one, $S_1=\{(0,0)\}$.
An interval is \emph{nondegenerate} if it contains two distinct points.

\Needspace{6\baselineskip}
\begin{definition}\label{def:types}
We distinguish four types of faces with $r_1,r_2\ge2$.
\begin{enumerate}[label=\textnormal{\Roman*.},leftmargin=2.5em]
\item \emph{Off-line.} Some $(a,b)\in F^*$ lies outside $L_F$, or equivalently, $2^{a+b}$ is not an integer.
\item \emph{Segment.} We have $F^*\subseteq L_F$, and some $T_v$ contains a nondegenerate interval.
\item \emph{Discrete.} We have $F_+^*\ne\varnothing$ and $F^*\subseteq L_F$, and every $T_v$ is finite.
\item \emph{Non-entropic.} We have $F_+^*=\varnothing$.
\end{enumerate}
\end{definition}

\begin{theorem}[Classification for ranks at least two]\label{cor:classification}
Every two-dimensional matroidal face $F=\langle M_1,M_2\rangle$ with $r_1,r_2\ge2$ belongs to exactly one of the four types in Definition~\ref{def:types}.
\end{theorem}
\begin{proof}
If $F_+^*=\varnothing$, the only possible entropic points are on the axes.
All of them lie in $L_F$, and no section contains a nondegenerate interval.
This gives Type IV alone.

Now assume $F_+^*\ne\varnothing$.
An entropic point outside $L_F$ gives Type I.
If $F^*\subseteq L_F$, the only remaining issue is whether a section can be infinite without containing an interval.
Theorem~\ref{thm:sections} rules this out.
Thus an infinite section gives Type II, and finite sections at every level give Type III.
\end{proof}

\medskip\noindent\textbf{A pointwise identity.}\quad
The key to the classification is that the linear equations defining $\Lin F$ also hold at every supported tuple.
Let $X_{N_n}$ characterize $\bh=a\br_1+b\br_2$ and fix $x\in\operatorname{supp}(X_{N_n})$.
Define $\bs_x(A)=-\log p(x_A)$.
All these quantities are finite, and $\bs_x(\varnothing)=0$.

Consider an elemental inequality that is tight on both rank functions.
It is tight at $\bh$, so it expresses either functional dependence or conditional independence.
At $x$ the corresponding identities are, respectively,
\[
 p(x)=p(x_{N_n\setminus\{i\}}),\qquad
 p(x_{iK})p(x_{jK})=p(x_K)p(x_{ijK}).
\]
Taking negative logarithms shows that $\bs_x$ satisfies the same linear equality.
The common tight equalities, together with normalization, define $\Lin F$.
Consequently, there are unique real coefficients $a_x,b_x$ such that
\[
 -\log p(x_A)=a_x\br_1(A)+b_x\br_2(A)\qquad(A\subseteq N_n).
\]
The coefficients $a_x,b_x$ need not be assumed nonnegative.
Their averages are $a$ and $b$ because $\sum_x p(x)\bs_x=\bh$.

For example, if $i,j$ are independent in both matroids, then $X_i\perp X_j$ and $-\log p(x_i)=a_x+b_x=-\log p(x_j)$.
Lemma~\ref{lem:uniform} forces both marginals to be uniform on the same number $v$ of values.
It follows that $a+b=\log v$.
This excludes a common independent pair in Type I.
\par\medskip\noindent\begin{minipage}{\linewidth}
\begin{example}\label{ex:overview}
Figure~\ref{fig:overview} compares the first three types in the region $a+b\le\log6$.

\textnormal{(a)} In the degree-five face $F_T$, the point $P=(1,\tfrac12)$ is entropic, yet $2^{a+b}=2\sqrt2\notin\vv$ (Example~\ref{ex:off}).
Here $M_T$ has rank two with parallel classes $\{1,2,3\},\{4\},\{5\}$, and $4,5$ are loops of $U_{2,3}^{123,5}$.

\textnormal{(b)} On the degree-four face $F_B$, every point of $S_v$ is entropic at every level (Example~\ref{ex:segments}(i)).

\textnormal{(c), (d)} The degree-four faces $F_G$ and $F_P$ have finite sections at every level.
On $S_5$, only the endpoints are entropic for $F_G$.
For $F_P$, the partition $5=4+1$ also gives the interior point $(\log5-\tfrac85,\tfrac85)$ (Example~\ref{ex:discrete}(i) and~\hyperlink{ex:discrete-partitions}{(ii)}).
Here $W_2^{ij}$ denotes the rank-two matroid on $N_4$ whose only nonsingleton parallel class is $\{i,j\}$.

Example~\ref{ex:iv} gives two faces of Type IV.
\par\smallskip
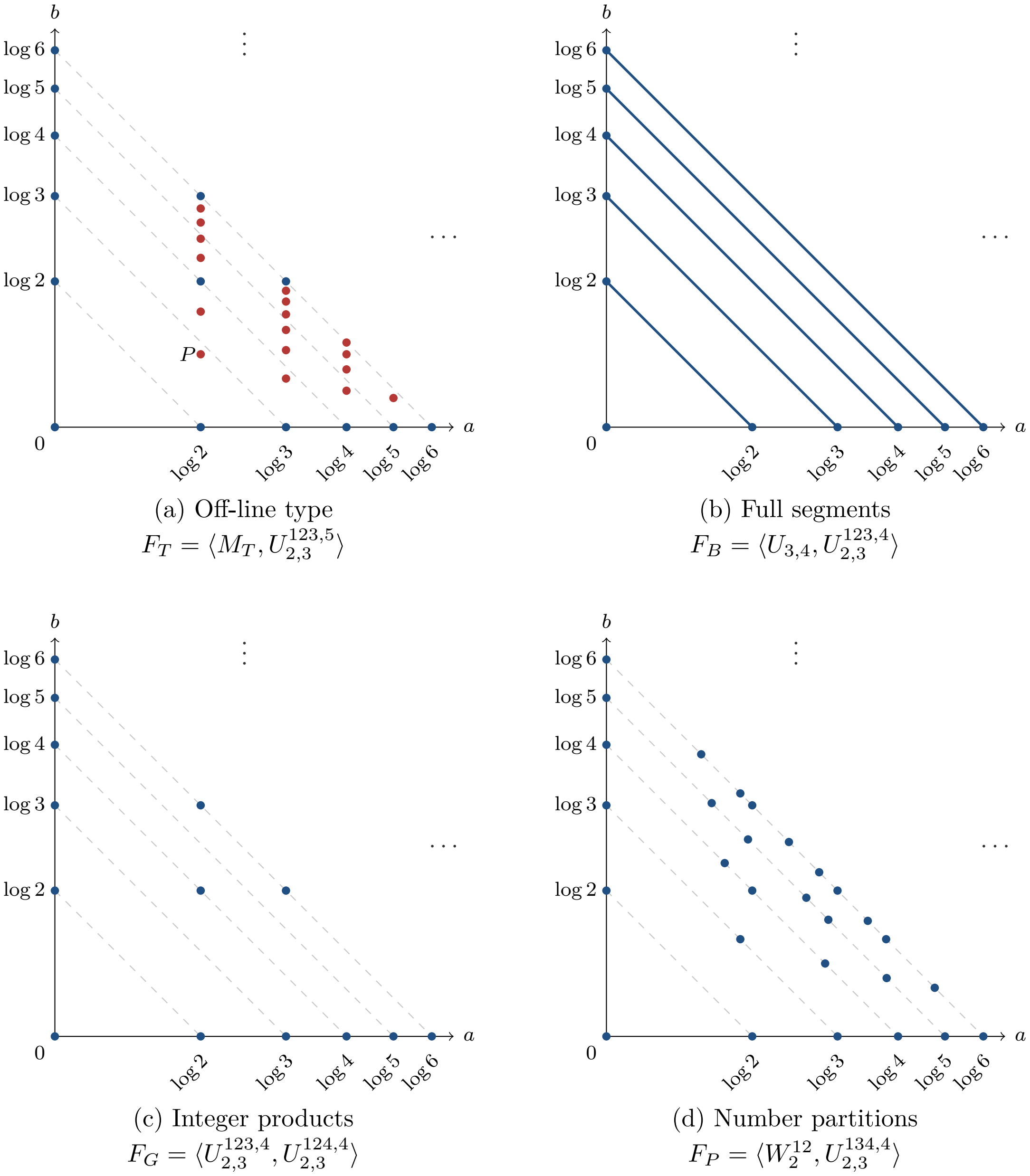
\centering
\newcommand*{\overviewcontinuation}{%
  \node[text=black!80,inner sep=0pt,font=\small] at (1.30,2.68) {$\vdots$};
  \node[text=black!80,inner sep=0pt,font=\small] at (2.68,1.30) {$\cdots$};
}
\begin{tikzpicture}[x=2.03cm,y=2.03cm,font=\scriptsize]
\draw[->] (0,0)--(2.734962500721156,0) node[right] {$a$};
\draw[->] (0,0)--(0,2.734962500721156) node[above] {$b$};
\overviewcontinuation
\draw[gray!45,dashed,thin] (0,1.0)--(1.0,0);
\node[left] at (0,1.0) {$\log 2$};
\node[below left=1pt,rotate=45] at (1.0,0) {$\log 2$};
\draw[gray!45,dashed,thin] (0,1.584962500721156)--(1.584962500721156,0);
\node[left] at (0,1.584962500721156) {$\log 3$};
\node[below left=1pt,rotate=45] at (1.584962500721156,0) {$\log 3$};
\draw[gray!45,dashed,thin] (0,2.0)--(2.0,0);
\node[left] at (0,2.0) {$\log 4$};
\node[below left=1pt,rotate=45] at (2.0,0) {$\log 4$};
\draw[gray!45,dashed,thin] (0,2.321928094887362)--(2.321928094887362,0);
\node[left] at (0,2.321928094887362) {$\log 5$};
\node[below left=1pt,rotate=45] at (2.321928094887362,0) {$\log 5$};
\draw[gray!45,dashed,thin] (0,2.584962500721156)--(2.584962500721156,0);
\node[left] at (0,2.584962500721156) {$\log 6$};
\node[below left=1pt,rotate=45] at (2.584962500721156,0) {$\log 6$};
\node[below left] at (0,0) {$0$};
\fill[bluept] (0.00000000000,0.00000000000) circle (1.65pt);
\fill[bluept] (0.00000000000,1.00000000000) circle (1.65pt);
\fill[bluept] (0.00000000000,1.58496250072) circle (1.65pt);
\fill[bluept] (0.00000000000,2.00000000000) circle (1.65pt);
\fill[bluept] (0.00000000000,2.32192809489) circle (1.65pt);
\fill[bluept] (0.00000000000,2.58496250072) circle (1.65pt);
\fill[bluept] (1.00000000000,0.00000000000) circle (1.65pt);
\fill[redpt] (1.00000000000,0.50000000000) circle (1.65pt);
\node[anchor=east,inner sep=1.7pt,font=\scriptsize] at (1,.5) {$P$};
\fill[redpt] (1.00000000000,0.79248125036) circle (1.65pt);
\fill[bluept] (1.00000000000,1.00000000000) circle (1.65pt);
\fill[redpt] (1.00000000000,1.16096404744) circle (1.65pt);
\fill[redpt] (1.00000000000,1.29248125036) circle (1.65pt);
\fill[redpt] (1.00000000000,1.40367746103) circle (1.65pt);
\fill[redpt] (1.00000000000,1.50000000000) circle (1.65pt);
\fill[bluept] (1.00000000000,1.58496250072) circle (1.65pt);
\fill[bluept] (1.58496250072,0.00000000000) circle (1.65pt);
\fill[redpt] (1.58496250072,0.33333333333) circle (1.65pt);
\fill[redpt] (1.58496250072,0.52832083357) circle (1.65pt);
\fill[redpt] (1.58496250072,0.66666666667) circle (1.65pt);
\fill[redpt] (1.58496250072,0.77397603163) circle (1.65pt);
\fill[redpt] (1.58496250072,0.86165416691) circle (1.65pt);
\fill[redpt] (1.58496250072,0.93578497402) circle (1.65pt);
\fill[bluept] (1.58496250072,1.00000000000) circle (1.65pt);
\fill[bluept] (2.00000000000,0.00000000000) circle (1.65pt);
\fill[redpt] (2.00000000000,0.25000000000) circle (1.65pt);
\fill[redpt] (2.00000000000,0.39624062518) circle (1.65pt);
\fill[redpt] (2.00000000000,0.50000000000) circle (1.65pt);
\fill[redpt] (2.00000000000,0.58048202372) circle (1.65pt);
\fill[bluept] (2.32192809489,0.00000000000) circle (1.65pt);
\fill[redpt] (2.32192809489,0.20000000000) circle (1.65pt);
\fill[bluept] (2.58496250072,0.00000000000) circle (1.65pt);
\node[align=center,anchor=north,font=\small] at (1.292481250360578,-.42) {(a) Off-line type\\[2pt]$F_T=\langle M_T,U_{2,3}^{123,5}\rangle$};
\end{tikzpicture}
\hspace{.6cm}
\begin{tikzpicture}[x=2.03cm,y=2.03cm,font=\scriptsize]
\draw[->] (0,0)--(2.734962500721156,0) node[right] {$a$};
\draw[->] (0,0)--(0,2.734962500721156) node[above] {$b$};
\overviewcontinuation
\draw[gray!45,dashed,thin] (0,1.0)--(1.0,0);
\node[left] at (0,1.0) {$\log 2$};
\node[below left=1pt,rotate=45] at (1.0,0) {$\log 2$};
\draw[gray!45,dashed,thin] (0,1.584962500721156)--(1.584962500721156,0);
\node[left] at (0,1.584962500721156) {$\log 3$};
\node[below left=1pt,rotate=45] at (1.584962500721156,0) {$\log 3$};
\draw[gray!45,dashed,thin] (0,2.0)--(2.0,0);
\node[left] at (0,2.0) {$\log 4$};
\node[below left=1pt,rotate=45] at (2.0,0) {$\log 4$};
\draw[gray!45,dashed,thin] (0,2.321928094887362)--(2.321928094887362,0);
\node[left] at (0,2.321928094887362) {$\log 5$};
\node[below left=1pt,rotate=45] at (2.321928094887362,0) {$\log 5$};
\draw[gray!45,dashed,thin] (0,2.584962500721156)--(2.584962500721156,0);
\node[left] at (0,2.584962500721156) {$\log 6$};
\node[below left=1pt,rotate=45] at (2.584962500721156,0) {$\log 6$};
\node[below left] at (0,0) {$0$};
\draw[bluept,line width=1.0pt] (0,1.0)--(1.0,0);
\draw[bluept,line width=1.0pt] (0,1.584962500721156)--(1.584962500721156,0);
\draw[bluept,line width=1.0pt] (0,2.0)--(2.0,0);
\draw[bluept,line width=1.0pt] (0,2.321928094887362)--(2.321928094887362,0);
\draw[bluept,line width=1.0pt] (0,2.584962500721156)--(2.584962500721156,0);
\fill[bluept] (0.00000000000,1.00000000000) circle (1.65pt);
\fill[bluept] (1.00000000000,0.00000000000) circle (1.65pt);
\fill[bluept] (0.00000000000,1.58496250072) circle (1.65pt);
\fill[bluept] (1.58496250072,0.00000000000) circle (1.65pt);
\fill[bluept] (0.00000000000,2.00000000000) circle (1.65pt);
\fill[bluept] (2.00000000000,0.00000000000) circle (1.65pt);
\fill[bluept] (0.00000000000,2.32192809489) circle (1.65pt);
\fill[bluept] (2.32192809489,0.00000000000) circle (1.65pt);
\fill[bluept] (0.00000000000,2.58496250072) circle (1.65pt);
\fill[bluept] (2.58496250072,0.00000000000) circle (1.65pt);
\fill[bluept] (0.00000000000,0.00000000000) circle (1.65pt);
\node[align=center,anchor=north,font=\small] at (1.292481250360578,-.42) {(b) Full segments\\[2pt]$F_B=\langle U_{3,4},U_{2,3}^{123,4}\rangle$};
\end{tikzpicture}
\par\vspace{1.1em}
\begin{tikzpicture}[x=2.03cm,y=2.03cm,font=\scriptsize]
\draw[->] (0,0)--(2.734962500721156,0) node[right] {$a$};
\draw[->] (0,0)--(0,2.734962500721156) node[above] {$b$};
\overviewcontinuation
\draw[gray!45,dashed,thin] (0,1.0)--(1.0,0);
\node[left] at (0,1.0) {$\log 2$};
\node[below left=1pt,rotate=45] at (1.0,0) {$\log 2$};
\draw[gray!45,dashed,thin] (0,1.584962500721156)--(1.584962500721156,0);
\node[left] at (0,1.584962500721156) {$\log 3$};
\node[below left=1pt,rotate=45] at (1.584962500721156,0) {$\log 3$};
\draw[gray!45,dashed,thin] (0,2.0)--(2.0,0);
\node[left] at (0,2.0) {$\log 4$};
\node[below left=1pt,rotate=45] at (2.0,0) {$\log 4$};
\draw[gray!45,dashed,thin] (0,2.321928094887362)--(2.321928094887362,0);
\node[left] at (0,2.321928094887362) {$\log 5$};
\node[below left=1pt,rotate=45] at (2.321928094887362,0) {$\log 5$};
\draw[gray!45,dashed,thin] (0,2.584962500721156)--(2.584962500721156,0);
\node[left] at (0,2.584962500721156) {$\log 6$};
\node[below left=1pt,rotate=45] at (2.584962500721156,0) {$\log 6$};
\node[below left] at (0,0) {$0$};
\fill[bluept] (0.00000000000,0.00000000000) circle (1.65pt);
\fill[bluept] (0.00000000000,1.00000000000) circle (1.65pt);
\fill[bluept] (1.00000000000,0.00000000000) circle (1.65pt);
\fill[bluept] (0.00000000000,1.58496250072) circle (1.65pt);
\fill[bluept] (1.58496250072,0.00000000000) circle (1.65pt);
\fill[bluept] (0.00000000000,2.00000000000) circle (1.65pt);
\fill[bluept] (1.00000000000,1.00000000000) circle (1.65pt);
\fill[bluept] (2.00000000000,0.00000000000) circle (1.65pt);
\fill[bluept] (0.00000000000,2.32192809489) circle (1.65pt);
\fill[bluept] (2.32192809489,0.00000000000) circle (1.65pt);
\fill[bluept] (0.00000000000,2.58496250072) circle (1.65pt);
\fill[bluept] (1.00000000000,1.58496250072) circle (1.65pt);
\fill[bluept] (1.58496250072,1.00000000000) circle (1.65pt);
\fill[bluept] (2.58496250072,0.00000000000) circle (1.65pt);
\node[align=center,anchor=north,font=\small] at (1.292481250360578,-.42) {(c) Integer products\\[2pt]$F_G=\langle U_{2,3}^{123,4},U_{2,3}^{124,4}\rangle$};
\end{tikzpicture}
\hspace{.6cm}
\begin{tikzpicture}[x=2.03cm,y=2.03cm,font=\scriptsize]
\draw[->] (0,0)--(2.734962500721156,0) node[right] {$a$};
\draw[->] (0,0)--(0,2.734962500721156) node[above] {$b$};
\overviewcontinuation
\draw[gray!45,dashed,thin] (0,1.0)--(1.0,0);
\node[left] at (0,1.0) {$\log 2$};
\node[below left=1pt,rotate=45] at (1.0,0) {$\log 2$};
\draw[gray!45,dashed,thin] (0,1.584962500721156)--(1.584962500721156,0);
\node[left] at (0,1.584962500721156) {$\log 3$};
\node[below left=1pt,rotate=45] at (1.584962500721156,0) {$\log 3$};
\draw[gray!45,dashed,thin] (0,2.0)--(2.0,0);
\node[left] at (0,2.0) {$\log 4$};
\node[below left=1pt,rotate=45] at (2.0,0) {$\log 4$};
\draw[gray!45,dashed,thin] (0,2.321928094887362)--(2.321928094887362,0);
\node[left] at (0,2.321928094887362) {$\log 5$};
\node[below left=1pt,rotate=45] at (2.321928094887362,0) {$\log 5$};
\draw[gray!45,dashed,thin] (0,2.584962500721156)--(2.584962500721156,0);
\node[left] at (0,2.584962500721156) {$\log 6$};
\node[below left=1pt,rotate=45] at (2.584962500721156,0) {$\log 6$};
\node[below left] at (0,0) {$0$};
\fill[bluept] (0.00000000000,0.00000000000) circle (1.65pt);
\fill[bluept] (0.00000000000,1.00000000000) circle (1.65pt);
\fill[bluept] (1.00000000000,0.00000000000) circle (1.65pt);
\fill[bluept] (0.00000000000,1.58496250072) circle (1.65pt);
\fill[bluept] (0.91829583405,0.66666666667) circle (1.65pt);
\fill[bluept] (1.58496250072,0.00000000000) circle (1.65pt);
\fill[bluept] (0.00000000000,2.00000000000) circle (1.65pt);
\fill[bluept] (0.81127812446,1.18872187554) circle (1.65pt);
\fill[bluept] (1.00000000000,1.00000000000) circle (1.65pt);
\fill[bluept] (1.50000000000,0.50000000000) circle (1.65pt);
\fill[bluept] (2.00000000000,0.00000000000) circle (1.65pt);
\fill[bluept] (0.00000000000,2.32192809489) circle (1.65pt);
\fill[bluept] (0.72192809489,1.60000000000) circle (1.65pt);
\fill[bluept] (0.97095059445,1.35097750043) circle (1.65pt);
\fill[bluept] (1.37095059445,0.95097750043) circle (1.65pt);
\fill[bluept] (1.52192809489,0.80000000000) circle (1.65pt);
\fill[bluept] (1.92192809489,0.40000000000) circle (1.65pt);
\fill[bluept] (2.32192809489,0.00000000000) circle (1.65pt);
\fill[bluept] (0.00000000000,2.58496250072) circle (1.65pt);
\fill[bluept] (0.65002242165,1.93494007907) circle (1.65pt);
\fill[bluept] (0.91829583405,1.66666666667) circle (1.65pt);
\fill[bluept] (1.00000000000,1.58496250072) circle (1.65pt);
\fill[bluept] (1.25162916739,1.33333333333) circle (1.65pt);
\fill[bluept] (1.45914791703,1.12581458369) circle (1.65pt);
\fill[bluept] (1.58496250072,1.00000000000) circle (1.65pt);
\fill[bluept] (1.79248125036,0.79248125036) circle (1.65pt);
\fill[bluept] (1.91829583405,0.66666666667) circle (1.65pt);
\fill[bluept] (2.25162916739,0.33333333333) circle (1.65pt);
\fill[bluept] (2.58496250072,0.00000000000) circle (1.65pt);
\node[align=center,anchor=north,font=\small] at (1.292481250360578,-.42) {(d) Number partitions\\[2pt]$F_P=\langle W_2^{12},U_{2,3}^{134,4}\rangle$};
\end{tikzpicture}
\captionsetup{hypcap=false}
\captionof{figure}{Entropic coefficient pairs with $a+b\le\log6$. The dashed lines mark the levels $S_v$. In (a), 17 entropic points lie off these lines (red) and 14 lie on them (blue). In (b) every point of each blue segment is entropic. In (c) and (d) the blue dots give the entire section at each level.}\label{fig:overview}
\end{example}
\end{minipage}
\par

\FloatBarrier

\Needspace{10\baselineskip}
\subsection{Type I. Entropic points outside the integer levels}\label{sec:T}
We first identify a configuration that allows $2^{a+b}$ to be nonintegral.
The configuration itself implies that the two rays span a face.
We will then prove that every face of Type I has this form.

Let $\br_1,\br_2$ generate distinct extreme rays of $\Gamma_n$.
Partition the ground set according to the two singleton ranks.
\begin{equation}\label{eq:supportpartition}
\begin{aligned}
L&=\{i\in N_n:\br_1(i)=\br_2(i)=0\},&
C&=\{i\in N_n:\br_1(i)=\br_2(i)=1\},\\
P_1&=\{i\in N_n:\br_1(i)=1,\ \br_2(i)=0\},&
P_2&=\{i\in N_n:\br_1(i)=0,\ \br_2(i)=1\}.
\end{aligned}
\end{equation}
Here $L$ consists of the common loops, $C$ of the common nonloops, and $P_i$ of the elements that are nonloops only in $M_i$.

Condition $\TT$ holds if the matroids can be ordered so that
\begin{equation}\label{eq:T}
\TT\qquad P_2=\varnothing\quad\text{and}\quad \br_1(C)=1.
\end{equation}
Equivalently, all nonloops of $M_2$ lie in a single parallel class of $M_1$.
That class may also contain elements of $P_1$.

\begin{theorem}[Entropy region under condition $\TT$]\label{thm:Texact}
Let $M_1,M_2$ be matroids of rank at least two whose rank functions generate distinct extreme rays of $\Gamma_n$.
If they are ordered as in~\eqref{eq:T}, then their rays span a two-dimensional face $F=\langle M_1,M_2\rangle$ and
\begin{equation}\label{eq:Tbounds}
F^*=\left\{\left(\log v_1,\frac{\log v_2}{v_1}\right):
       v_1\in\chi_{M_1},\ v_2\in\chi_{M_2}\right\}.
\end{equation}
Equivalently, for $a,b\ge0$, the polymatroid $a\br_1+b\br_2$ is entropic if and only if both $a\br_1$ and $(2^a b)\br_2$ are entropic.
\end{theorem}

\begin{proof}
\emph{The face property.}
Let $G$ be the smallest face containing the two rays.
We show that the values of $\bh\in G$ on two singletons determine all of $\bh$.
Omit the common loops, so the ground set is $P_1\sqcup C$.
The set $P_1$ spans $M_1$.
Indeed, if it did not, $\br_1(C)=1$ would imply $\br_1(P_1)+\br_1(C)=r_1$, contradicting connectedness on the nonloops.
Fix $i_0\in P_1$ and $c_0\in C$, and write $u=\bh(i_0)$ and $w=\bh(c_0)$.

For $e\in C$, restricting $M_1$ to $P_1\cup\{e\}$ deletes only parallel copies and hence preserves connectedness.
The restriction of $M_2$ has $e$ as its only nonloop.
Every valid inequality on the restriction that is tight on both restricted ranks is tight throughout $G$ after lifting to the full ground set.
Proposition~\ref{prop:singleton-face} therefore gives
\[
\bh(B)=u\br_1(B),\qquad
\bh(B\cup\{e\})=u\br_1(B\cup\{e\})+t_e
\quad(B\subseteq P_1),
\]
where $u,t_e\ge0$.
Evaluation at $i_0$ shows that the first coefficient is independent of $e$.

To compare the $t_e$, contract $P_1$.
The two ranks become zero and $\br_2|_C$, respectively.
Every tight elemental inequality of $\br_2|_C$ lifts, by conditioning on $P_1$, to an equality on both original rays and thus on $G$.
Since $\br_2|_C$ generates an extreme ray, we obtain
\[
\bh(P_1\cup B)-\bh(P_1)=t\br_2(B)
\quad(B\subseteq C),\qquad t\ge0.
\]
The restriction and contraction formulas evaluate $\bh(P_1\cup\{e\})-\bh(P_1)$ as $t_e$ and $t$, respectively.
Thus $t_e=t$ for every $e\in C$.
Evaluating at $c_0$ gives $w=u+t$.

For an arbitrary set $A$, put $A_1=A\cap P_1$ and $A_2=A\cap C$.
If $A_2\ne\varnothing$, choose $e\in A_2$.
Submodularity for $P_1\cup\{e\}$ and $A$ is tight on both matroid ranks, so on $G$ we have
\[
\bh(A)=\bh(A_1\cup\{e\})+\bh(P_1\cup A_2)-\bh(P_1\cup\{e\}).
\]
Substituting the two formulas gives the following identity, which also holds when $A_2=\varnothing$.
\begin{equation}\label{eq:recover}
\bh(A)=(\br_1(A)-\br_2(A))u+\br_2(A)w,\qquad w\ge u\ge0.
\end{equation}
Hence $\bh=u\br_1+(w-u)\br_2$ with nonnegative coefficients.
This proves $G=\langle M_1,M_2\rangle=F$.

\emph{Constructing the entropic pairs.}
The factor $1/v_1$ in~\eqref{eq:Tbounds} comes from using the second random vector on just one of $v_1$ equally likely events.
Fix $v_i\in\chi_{M_i}$.
Take independent vectors $U_{N_n}$ and $Z_C$ characterizing $(\log v_1)\br_1$ and $(\log v_2)\br_2|_C$.
Since the elements of $C$ are parallel in $M_1$, the variables $U_c$, $c\in C$, determine one another.
After relabeling their values, we may identify all of them with one variable $W$ uniform on $v_1$ values.
Fix one value $w_0$ and set
\[
 X_i=U_i\quad(i\in P_1),\qquad
 X_c=\begin{cases}(W,Z_c),&W=w_0,\\(W,0),&W\ne w_0\end{cases}
 \quad(c\in C).
\]
For $B\subseteq P_1$ and nonempty $D\subseteq C$, the vector $X_D$ determines $W$.
Conditioning on $W$ and using independence gives
\[
 H(X_B,X_D)=H(U_B,W)+\frac{1}{v_1}H(Z_D)
 =(\log v_1)\br_1(B\cup D)+\frac{\log v_2}{v_1}\br_2(D).
\]
Since the elements of $P_1$ are loops of $M_2$, $\br_2(D)=\br_2(B\cup D)$.
For $D=\varnothing$ the entropy is simply $H(U_B)$.
This proves sufficiency, including the cases $v_1=1$ and $v_2=1$.
More generally, for each $W=w$ we may use an independent vector with entropy function $(\log q_w)\br_2|_C$.
The resulting coefficient is $b=v_1^{-1}\sum_w\log q_w$, and $\prod_w q_w\in\chi_{M_2}$ by multiplicative closure.

\emph{Recovering the common variable.}
Conversely, suppose $X_{N_n}$ characterizes $a\br_1+b\br_2$.
We will recover a variable $W$ of entropy $a$ from $Y=X_{P_1}$ and also from each $X_c$, $c\in C$.
Since $P_1$ spans $M_1$ and consists of loops of $M_2$, for every nonempty $D\subseteq C$ we have
\[
 H(X_D)=a+b\br_2(D),\qquad H(X_D\mid Y)=b\br_2(D),\qquad I(Y;X_D)=a.
\]
In particular, $I(Y;X_C\mid X_c)=I(Y;X_C)-I(Y;X_c)=0$ for every $c\in C$.
Thus the conditional law of $Y$ given $X_C$ depends only on $X_c$ for each such $c$.
Define the random probability vector
\[
 W=\bigl(\Pr(Y=y\mid X_C)\bigr)_{y\in\operatorname{supp}(Y)} .
\]
Each $X_c$ determines $W$.
For every $x_C$ that gives $W=w$, the conditional law of $Y$ is $w$, so $Y\perp X_C\mid W$.

To show that $Y$ determines $W$, choose $i,j\in C$ independent in $M_2$.
The conditional entropy formula gives $I(X_i;X_j\mid Y)=b+b-2b=0$.
For each supported $y$, the conditional support of $(X_i,X_j)$ is a Cartesian product.
On that product the value of $W$ computed from $X_i$ agrees with the one computed from $X_j$.
Fixing one coordinate and varying the other shows that $W$ is constant given $Y=y$.
The chain rule now gives
\[
 a=I(Y;X_C)=I(Y;W)+I(Y;X_C\mid W)=H(W).
\]

\emph{Recovering the two rays.}
Keep $X_{P_1}$ and replace every coordinate in $C$ by $W$.
For nonempty $D\subseteq C$, we have $H(X_D\mid W)=H(X_D)-H(W)=b\br_2(D)$.
Since $Y\perp X_C\mid W$, the same identity holds after conditioning also on $X_B$ for any $B\subseteq P_1$.
Consequently,
\[
 H(X_B,W)=H(X_B,X_D)-H(X_D\mid X_B,W)=a\br_1(B\cup D).
\]
Together with $H(X_B)=a\br_1(B)$, this shows that the modified vector characterizes $a\br_1$.
The ray characterization gives $a=\log v_1$ for some $v_1\in\chi_{M_1}$ and makes $W$ uniform on $v_1$ values.
This includes the constant case $a=0$, $v_1=1$.

For each value $w$ of $W$, let $\mathbf g_w$ be the entropy function of $X_C$ given $W=w$, extended by constant coordinates outside $C$.
Averaging over $W$ gives
\[
 \frac{1}{v_1}\sum_w\mathbf g_w=b\br_2 .
\]
For $b>0$, extremality of the ray of $M_2$ forces every summand onto that ray.
For $b=0$, every summand is zero by nonnegativity.
Since each $\mathbf g_w$ is entropic, $\mathbf g_w=(\log q_w)\br_2$ for some $q_w\in\chi_{M_2}$.
Adding the conditional entropy functions by Lemma~\ref{lem:entropyadd} gives
\[
 v_1 b=\sum_w\log q_w=\log v_2,\qquad v_2=\prod_w q_w\in\chi_{M_2}.
\]
This proves necessity and completes the characterization.
\end{proof}

\begin{corollary}\label{cor:Toff}
A two-dimensional matroidal face $F=\langle M_1,M_2\rangle$ with $r_1,r_2\ge2$ is of Type I if and only if the matroids can be ordered so that $\TT$ holds and
\begin{equation}\label{eq:E}
\chi_{M_1}\ne\{1\}\quad\text{and}\quad \chi_{M_2}\ne\{1\}.
\end{equation}
\end{corollary}
\begin{proof}
\emph{Necessity.}
Take $(a,b)\in F^*\setminus L_F$ and let $X_{N_n}$ characterize it.
By Section~\ref{sec:highclassification}, $C$ cannot contain a pair independent in both matroids.
Also $C\ne\varnothing$. Otherwise the restrictions to $P_1$ and $P_2$ would give entropic multiples of the two rank functions separately, forcing $a=\log v_1$ and $b=\log v_2$ and hence $a+b=\log(v_1v_2)$.

We claim that $C$ has rank one in at least one matroid.
Indeed, if it had rank at least two in both, choose a pair in $C$ independent in $M_1$.
If the pair is parallel in $M_2$, choose a third element of $C$ outside its $M_2$-parallel class.
Both new pairs are independent in $M_2$, and at least one is independent in $M_1$.
This contradicts the preceding paragraph.
Order the matroids so that $\br_1(C)=1$.

As in the proof of Theorem~\ref{thm:Texact}, $P_1$ spans $M_1$.
Choose two elements of $P_1$ independent in $M_1$.
Their marginal probabilities coincide on every supported pair by the pointwise identity in Section~\ref{sec:highclassification}.
The two variables are independent, so Lemma~\ref{lem:uniform} gives $a_x=\log v_1$ for every supported tuple $x$.

Suppose $P_2\ne\varnothing$.
There exist $j\in P_2$ and $c\in C$ independent in $M_2$, since otherwise all nonloops of $M_2$ would be parallel.
Then $X_j\perp X_c$, and the pointwise identity yields
\[
 p(x_c)=2^{-a_x-b_x}=p(x_j)/v_1.
\]
The joint support is a Cartesian product, so fixing either coordinate makes the other marginal constant.
It follows that $b=\log v_2$ and $a+b=\log(v_1v_2)$, a contradiction.
Thus $P_2=\varnothing$, proving $\TT$.
Both coefficients are positive, so~\eqref{eq:Tbounds} implies~\eqref{eq:E}.

\emph{Sufficiency.}
For a pair in~\eqref{eq:Tbounds}, $2^{a+b}=v_1v_2^{1/v_1}$.
This is an integer exactly when $v_2$ is a perfect $v_1$th power.
Indeed, if $v_1v_2^{1/v_1}$ is an integer, then $v_2^{1/v_1}$ is rational.
Writing this rational number in lowest terms shows that its denominator must be one.
The converse is immediate.

Choose $s\in\chi_{M_1}$ and $v_2\in\chi_{M_2}$ both greater than one.
By multiplicative closure we may take $v_1=s^k\in\chi_{M_1}$ with $v_1>\log v_2$.
Then $1<v_2<2^{v_1}$, so $v_2$ cannot be a perfect $v_1$th power.
Formula~\eqref{eq:Tbounds} gives the desired point outside $L_F$.
\end{proof}

Under $\TT$, if $\chi_{M_2}=\{1\}$ only the $a$-axis section remains, and if $\chi_{M_1}=\{1\}$ only the $b$-axis section remains.
If both equal $\{1\}$, the origin is the only entropic point.
All three cases give Type IV.
For two rank-two matroids, representability over a sufficiently large finite field ensures~\eqref{eq:E}.

Even when $F^*$ contains points outside $L_F$, it is \emph{locally finite}, meaning that $F^*\cap[0,R]^2$ is finite for every $R>0$.
Indeed, under $\TT$, the inequality $a+b\le\log V$ bounds the parameters in~\eqref{eq:Tbounds} by $v_1\le V$ and $v_2\le\lfloor(V/v_1)^{v_1}\rfloor$.
On $S_v$ the perfect-power criterion requires $v_1\mid v$ and $v_2=(v/v_1)^{v_1}$.
Hence
\begin{equation}\label{eq:Tsection}
 T_v=\{\log v_1:v_1\in\chi_{M_1},\ v_1\mid v,\ (v/v_1)^{v_1}\in\chi_{M_2}\}.
\end{equation}

\Needspace{6\baselineskip}
\begin{example}\label{ex:off}
For $F_T=\langle M_T,U_{2,3}^{123,5}\rangle$ in Figure~\ref{fig:overview}(a), the parallel classes of $M_T$ are $C=\{1,2,3\}$, $\{4\}$, and $\{5\}$.
The second matroid has nonloop set $C$, so $\TT$ holds.
Both matroids simplify to $U_{2,3}$.
For any $q\in\vv$, independent uniform variables $U,V$ on $\mathbb Z_q$ give the triple $(U,V,U+V)$ with entropy function $(\log q)\br_{U_{2,3}}$.
Hence both p-characteristic sets equal $\vv$, and Theorem~\ref{thm:Texact} gives
\begin{equation}\label{eq:exactT}
 F_T^*=\left\{\left(\log v_1,\frac{\log v_2}{v_1}\right):v_1,v_2\in\vv\right\}.
\end{equation}

On the integer levels,~\eqref{eq:Tsection} gives $T_v=\{\log d:d\in\vv,\ d\mid v\}$.
Taking $v_1=v_2=2$ instead gives the point $P=(1,\tfrac12)$ outside $L_F$, since $2^{3/2}=2\sqrt2$.
\end{example}

\Needspace{12\baselineskip}
\subsection{Type II. Entropic line segments}\label{sec:B}
\subsubsection{Sections at a fixed level}
We first prove the finiteness assertion used in the classification.
The proof applies to all four types.
Its main step is to bound the alphabet sizes in terms of $v$ whenever $T_v$ can be infinite.

\begin{theorem}[Structure of a section]\label{thm:sections}
Let $F=\langle M_1,M_2\rangle$ be a two-dimensional matroidal face with $r_1,r_2\ge2$.
For every integer $v\ge2$, $T_v$ is a finite union of closed intervals and isolated points.
Consequently, $T_v$ is infinite if and only if it contains a nondegenerate interval.
\end{theorem}
\begin{proof}
Fix $v\ge2$ and assume $T_v\ne\varnothing$.
Take $a\in T_v$, put $b=\log v-a$, and let $X_{N_n}$ characterize the pair.
Recall the pointwise argument in Section~\ref{sec:highclassification}.
If $J_F$ consists of the linear forms in~\eqref{eq:elemental} that vanish on both rank functions, then
\begin{equation}\label{eq:span}
\{\bs\in\mathcal H_n:\bs(\varnothing)=0,\ J(\bs)=0\text{ for all }J\in J_F\}
=\Lin F.
\end{equation}
For each supported $x$, the vector $\bs_x(A)=-\log p(x_A)$ lies in this space.
Expanding in the basis $(\br_1,\br_2)$ and averaging gives
\begin{equation}\label{eq:sx}
-\log p(x_A)=a_{x}\br_1(A)+b_{x}\br_2(A),\qquad
\sum_{x} p(x)a_{x}=a,\quad \sum_{x} p(x)b_{x}=b.
\end{equation}
\emph{When one of the sets $P_i$ has rank at least two.}
If $\br_1(P_1)\ge2$, choose $i,j\in P_1$ independent in $M_1$.
Then $X_i\perp X_j$ and~\eqref{eq:sx} gives $p(x_i)=p(x_j)$ on every supported pair.
Lemma~\ref{lem:uniform} yields $a=\log m$ for an integer $1\le m\le v$.
This leaves only finitely many choices of $a$.
If $\br_2(P_2)\ge2$, the same argument gives $b=\log m$ and hence $a=\log v-\log m$.

\emph{A uniform bound on the support.}
Now suppose $\br_1(P_1),\br_2(P_2)\le1$.
Then $C$ spans both matroids.
For instance, if $C$ did not span $M_1$, we would have
\[
r_1\le \br_1(P_1)+\br_1(C)
\le1+\br_1(C)\le r_1.
\]
Equality throughout implies $\br_1(P_1)=1$ and $\br_1(C)=r_1-1\ge1$.
This would split the nonloops into a nontrivial direct sum, contradicting connectedness.
The same argument applies to $M_2$.

Since $C$ has rank at least two in each matroid, it contains a pair independent in both, as shown in the proof of Corollary~\ref{cor:Toff}.
The pointwise argument gives $a_x+b_x=\log v$ on every supported tuple.
Equation~\eqref{eq:sx} now makes every $X_c$, $c\in C$, uniform on $v$ values.
Moreover, $\bh(C)=\bh(N_n)$, so $X_C$ determines the full vector.
Its joint support has size at most $d=v^{|C|}$, independently of $a$.
We may therefore relabel each coordinate in a fixed alphabet of size $d$.

\emph{From distributions to intervals.}
Fix $c\in C$.
Let $K_v$ be the set of joint laws on these alphabets that satisfy the common tight equalities and make $X_c$ uniform on the first $v$ symbols.
This is a compact semialgebraic subset of the probability simplex.
Indeed, normalization, nonnegativity, and the prescribed marginal are linear constraints.
Each conditional independence amounts to polynomial equations of the form
\[
p(x_i,x_j,x_K)p(x_K)=p(x_i,x_K)p(x_j,x_K),
\]
and $H(X_i\mid X_K)=0$ amounts to $p(x_i,x_K)p(x_i',x_K)=0$ for all $x_i\ne x_i'$ and all $x_K$.
These equations remain valid at the boundary of the simplex.

Every law in $K_v$ gives an entropy function in $F$ with $a+b=H(X_c)=\log v$.
Conversely, the support bound lets us characterize every point of the section by some law in $K_v$.
Thus $T_v$ is the image of $K_v$ under the map that sends a law to the first coefficient of its entropy function.
This map is continuous, since entropy is continuous on a finite probability simplex and the coefficient is linear on $\Lin F$.

Over $\R$, a semialgebraic set has finitely many connected components~\cite[Theorem 6.4 and the ensuing discussion]{RAG}.
Each component of $K_v$ is compact, so its continuous image in $\R$ is a closed interval or a singleton.
Taking their union proves the theorem.
\end{proof}

\subsubsection{Elementary quotients}
We next ask what an infinite section implies about the two rank functions.
Order the matroids so that $r_1\ge r_2$, and put $\Delta(A)=\br_1(A)-\br_2(A)$.
The relevant condition is that once the ranks differ, their difference remains equal to one on every larger set.
More precisely, we use the condition
\begin{equation}\label{eq:Q}
\QQ\qquad \begin{aligned}[c]
&\Delta(A)\in\{0,1\} && (A\subseteq N_n),\\
&\Delta(A)\le\Delta(B) && (A\subseteq B\subseteq N_n),\\
&\Delta(N_n)=1.
\end{aligned}
\end{equation}

\begin{definition}\label{def:quotient}
For matroids $M_1,M_2$ on $N_n$, we call $M_2$ an \emph{elementary quotient} of $M_1$ if a matroid $N$ on $N_n\cup\{e\}$ satisfies $N\setminus e=M_1$ and $N/e=M_2$, where the new element $e$ is neither a loop nor a coloop~\cite[Sec.~7.3]{Oxley}.
We call $N$ the corresponding single-element extension of $M_1$.
\end{definition}

\begin{lemma}\label{lem:quotient}
Condition $\QQ$ holds if and only if $M_2$ is an elementary quotient of $M_1$.
For a fixed label $e$, the extension $N$ is unique. Its rank function satisfies, for every $A\subseteq N_n$,
\begin{equation}\label{eq:extension}
\br_N(A)=\br_1(A)\quad\text{and}\quad \br_N(A\cup\{e\})=\br_2(A)+1.
\end{equation}
\end{lemma}
\begin{proof}
Suppose $\QQ$ holds and define $\br_N$ by~\eqref{eq:extension}.
It is normalized and integer-valued.
Adding an old element increases the rank by zero or one.
Adding $e$ to $A$ increases the rank by $1-\Delta(A)\in\{0,1\}$.
For two sets both omitting $e$ or both containing $e$, submodularity follows from that of $\br_1$ or $\br_2$, respectively.
For $A$ and $B\cup\{e\}$, where $A,B\subseteq N_n$, the submodularity difference is
\begin{align*}
&\br_1(A)+\br_2(B)-\br_2(A\cup B)-\br_1(A\cap B)\\
&\quad=\br_1(A)+\br_1(B)-\br_1(A\cup B)-\br_1(A\cap B)
+\Delta(A\cup B)-\Delta(B)\ge0.
\end{align*}
Thus $\br_N$ is a matroid rank function.
Since $\br_N(e)=1$ and $r_N=r_1$, the element $e$ is neither a loop nor a coloop.

Conversely, if $M_1=N\setminus e$ and $M_2=N/e$ as in Definition~\ref{def:quotient}, then
\[
\Delta(A)=1-[\br_N(A\cup\{e\})-\br_N(A)].
\]
The increment in brackets is zero or one and is nonincreasing under inclusion.
Since $e$ is not a coloop, $\Delta(N_n)=1$.
This proves $\QQ$, and~\eqref{eq:extension} determines $N$ uniquely.
\end{proof}

\Needspace{8\baselineskip}
\begin{theorem}[Infinite sections and elementary quotients]\label{thm:B}
Let $F=\langle M_1,M_2\rangle$ be a two-dimensional matroidal face with $r_1\ge r_2\ge2$.
\begin{enumerate}
\item If $T_v$ is infinite for some integer $v\ge2$, then $M_2$ is an elementary quotient of $M_1$.
\item Suppose $M_2$ is an elementary quotient of $M_1$ with extension $N$. For every $v\in\chi_N$, the entire segment $S_v$ is entropic, that is, $T_v=[0,\log v]$.
\end{enumerate}
\end{theorem}

\begin{proof}
\emph{1. Necessity of the quotient condition.}
Fix $v\ge2$ for which $T_v$ is infinite and put $c=\log v$.
We show that a change in a nonzero rank difference would leave only finitely many possible values of $a$.

By the proof of Theorem~\ref{thm:sections}, $\br_1(P_1),\br_2(P_2)\le1$.
For every distribution characterizing a point of this section, $C$ spans both matroids, the support has at most $d=v^{|C|}$ tuples, and $a_x+b_x=c$ on that support.
Hence~\eqref{eq:sx} becomes
\begin{equation}\label{eq:normprob}
-\log p(x_A)=c\br_2(A)+a_{x}\Delta(A).
\end{equation}
Suppose that $\Delta(A)\ne0$ and $\Delta(A\cup\{i\})\ne\Delta(A)$ for some $A$ and $i\notin A$.
By~\eqref{eq:normprob}, the value of $x_A$ determines $a_x$ for every supported extension $x$ of $x_A$.
Write $a_x=\tau(x_A)$ and set $\delta_j=\br_j(A\cup\{i\})-\br_j(A)$ for $j=1,2$.
The two increments are distinct elements of $\{0,1\}$.
Subtracting~\eqref{eq:normprob} for $A$ from the identity for $A\cup\{i\}$ gives
\[
-\log p(x_i\mid x_A)=c\delta_2+\tau(x_A)(\delta_1-\delta_2).
\]
The right-hand side is independent of $x_i$.
Thus, given $x_A$, the variable $X_i$ is uniform on some $m$ values with $1\le m\le d$.
Solving for $\tau(x_A)$ and then using~\eqref{eq:normprob} gives
\[
\tau(x_A)=t_m=
\begin{cases}\log m,&(\delta_1,\delta_2)=(1,0),\\
c-\log m,&(\delta_1,\delta_2)=(0,1),\end{cases}
\qquad p(x_A)=q_m=v^{-\br_2(A)}2^{-t_m\Delta(A)}.
\]
For fixed $M_1,M_2,v,A,i$, the numbers $t_m,q_m$ depend only on $m$.
Let $k_m$ count the supported values $x_A$ for which the conditional support has size $m$.
Grouping the terms in~\eqref{eq:sx} by $x_A$ gives
\begin{equation}\label{eq:finiteouter}
\begin{aligned}
a&=\sum_{x_A:p(x_A)>0}p(x_A)\tau(x_A)=\sum_{m=1}^d k_m q_m t_m,\\
&k_m\in\Z_{\ge0},\qquad \sum_{m=1}^d k_m\le d,\qquad
\sum_{m=1}^d k_m q_m=1.
\end{aligned}
\end{equation}

Only finitely many integer vectors $(k_1,\ldots,k_d)$ meet these constraints.
Equation~\eqref{eq:finiteouter} would therefore confine $T_v$ to a finite set, a contradiction.

We have proved that every nonzero value of $\Delta$ persists on supersets.
Some such value exists because the rank functions are distinct, and all nonzero values must equal $\Delta(N_n)$.
Along a chain that adds one element at a time, the first nonzero difference is $1$ or $-1$.
Since $r_1\ge r_2$, it must be $1$.
This proves $\QQ$, so Lemma~\ref{lem:quotient} gives the elementary quotient.

\emph{2. Constructing a full segment.}
Let $v\in\chi_N$ and take a $\operatorname{VOA}(N,v)$.
We vary the distribution of the new column while keeping the row uniform conditional on that column.
Specifically, choose $Z$ on $\Iv$ with an arbitrary law $p$ and then choose uniformly among the $v^{r_N-1}$ rows whose $e$-entry is $Z$.
Write $X_{N_n}$ for the remaining entries of the sampled row.

For each $A\subseteq N_n$, the projection onto $A\cup\{e\}$ shows that, conditional on any supported value of $Z$, the vector $X_A$ is uniform on $v^{\br_2(A)}$ values.
Thus $H(X_A\mid Z)=(\log v)\br_2(A)$.
If $\Delta(A)=0$, then adding $e$ raises the rank by one.
Every projected $A$-row occurs equally often with every value of $Z$, so $X_A\perp Z$.
If $\Delta(A)=1$, adding $e$ leaves the rank unchanged, so $X_A$ determines $Z$.
Hence $I(X_A;Z)=\Delta(A)H(Z)$ in both cases.
Adding this quantity to the conditional entropy gives
\begin{equation}\label{eq:VOAformula}
H(X_A)=H(Z)\br_1(A)+[\log v-H(Z)]\br_2(A).
\end{equation}
As $p$ varies continuously from a point mass to the uniform distribution, $H(Z)$ takes every value in $[0,\log v]$.
This proves the second assertion.
\end{proof}

The two assertions have different hypotheses.
Condition $\QQ$ is necessary for an infinite section, but it does not guarantee one.
In Example~\ref{ex:iv}(ii), $\QQ$ holds and each $T_v$ has at most one point.
Conversely, $v\in\chi_N$ suffices for a full section, but Example~\ref{ex:segments}(ii) gives a full section at a level outside $\chi_N$.

\subsubsection{Inner and outer bounds}
For every face considered in this section, the ray characterization in Section~\ref{sec:pchar} gives
\begin{equation}\label{eq:axes}
\begin{split}
F^*\cap\{b=0\}&=\{(\log v_1,0):v_1\in\chi_{M_1}\},\\
F^*\cap\{a=0\}&=\{(0,\log v_2):v_2\in\chi_{M_2}\}.
\end{split}
\end{equation}
Independent addition (Lemma~\ref{lem:entropyadd}) gives the product inner bound
\begin{equation}\label{eq:I0}
F_{I,0}=\{(\log v_1,\log v_2):v_1\in\chi_{M_1},\ v_2\in\chi_{M_2}\}\subseteq F^*.
\end{equation}

If $\QQ$ holds with extension $N$, we also have
\begin{equation}\label{eq:Bbounds}
F_{I,Q}\coloneqq\bigcup_{v\in\chi_N}S_v
\ \subseteq\ F^*\ \subseteq\
F_{O,Q}\coloneqq\bigcup_{v\in\Z_{>0}}S_v.
\end{equation}
Theorem~\ref{thm:B}(2) gives the inner inclusion.
For the outer inclusion, observe that $\TT$ would imply $\Delta(P_1)=\br_1(P_1)=r_1\ge2$ in the ordering of~\eqref{eq:T}.
Exchanging the matroids reverses the sign of this difference.
Thus $\TT$ is incompatible with $\QQ$ in either ordering.
Corollary~\ref{cor:Toff} now gives $F^*\subseteq L_F$.

If $\chi_N$ contains any $v>1$, then~\eqref{eq:Bbounds} proves that $F$ is of Type II.
If $\chi_N=\{1\}$, the array construction gives only the origin.
The axes are still determined by~\eqref{eq:axes}, but the existence of interior points requires a separate argument.

\Needspace{6\baselineskip}
\begin{example}\label{ex:segments}\leavevmode
\begin{enumerate}[label=(\roman*),leftmargin=2.3em,topsep=3pt,itemsep=4pt]
\item \emph{A full section at every level.}
For $F_B=\langle U_{3,4},U_{2,3}^{123,4}\rangle$, add a parallel copy of element $4$ to $U_{3,4}$.
The resulting extension admits an array of every order by the circuit construction.
Thus~\eqref{eq:Bbounds} recovers the characterization in~\cite[Theorem IV-E.3]{PartI},
\begin{equation}\label{eq:exactB}
F_B^*=L_{F_B}=\bigcup_{v\in\vv}S_v.
\end{equation}
An explicit construction takes $U,V$ independent and uniform on $\mathbb Z_v$ and $Z$ independent of $(U,V)$ with arbitrary law on $\mathbb Z_v$.
The vector $(U,V,Z-U-V,Z)$ has coefficients $(H(Z),\log v-H(Z))$.
\item \emph{A full section beyond the array bound.}
Fix an element $e$ of the Fano matroid $F_7$ and take $F=\langle F_7\setminus e,F_7/e\rangle$.
The first five nontrivial levels give
\[
T_v=
\begin{cases}
[0,\log v],&v=2,4,6,\\
\{0,\log v\},&v=3,5.
\end{cases}
\]
Here $\chi_{F_7}=\{2^k:k\in\Z_{\ge0}\}$~\cite[Proposition 4.1]{MatroidPartitions}, so Theorem~\ref{thm:B} fills $S_2$ and $S_4$.
At levels $3$ and $5$, the Latin squares on the four triangles force the joint support to have size $v^2$ or $v^3$ and the law to be uniform. This leaves only the endpoints.
At level $6$, a construction over the symmetric group $\mathfrak S_3$ gives $0\le a\le2$.
Adding the point $(\log3,0)$ to $S_2$ gives $\log3\le a\le\log6$.
These intervals overlap and fill $S_6$, even though $6\notin\chi_{F_7}$.
\hyperref[app:fano]{Appendix~A} proves these assertions.
\end{enumerate}
\end{example}

\subsection{Type III. Discrete entropy regions}\label{sec:C}
Every face of Type III satisfies
\begin{equation}\label{eq:Cbounds}
F_{I,0}\subseteq F^*\subseteq L_F,\qquad |T_v|<\infty\quad(v\ge2),
\end{equation}
with exact axis sections given by~\eqref{eq:axes}.
In particular, $F^*$ is locally finite.
Every bounded subset of the coefficient quadrant lies in $a+b\le R$ for some $R$, so it meets only levels $v\le2^R$, each contributing finitely many points.

A useful way to identify Type III is to rule out $\TT$ and $\QQ$ in both orderings.
Corollary~\ref{cor:Toff} then confines $F^*$ to $L_F$, and Theorem~\ref{thm:B} makes every section finite.
It remains to find an interior point.
The product bound~\eqref{eq:I0} supplies one whenever both p-characteristic sets contain an integer greater than one.
For a quotient pair, the absence of a known array alone does not establish Type III.

The proofs also give finite lists of candidates for $T_v$.
If $\br_1(P_1)\ge2$, then $a=\log m$ for some integer $1\le m\le v$.
If $\br_2(P_2)\ge2$, the same restriction holds for $b$.
When both conditions hold, $a=\log d$ for a divisor $d$ of $v$.
When both ranks on $P_i$ are at most one and a nonzero rank difference changes on adding an element, the integer vectors in~\eqref{eq:finiteouter} give a finite list.

The following degree-four examples from~\cite{PartI,PartII} show how the exact sections depend on the underlying combinatorial structures.

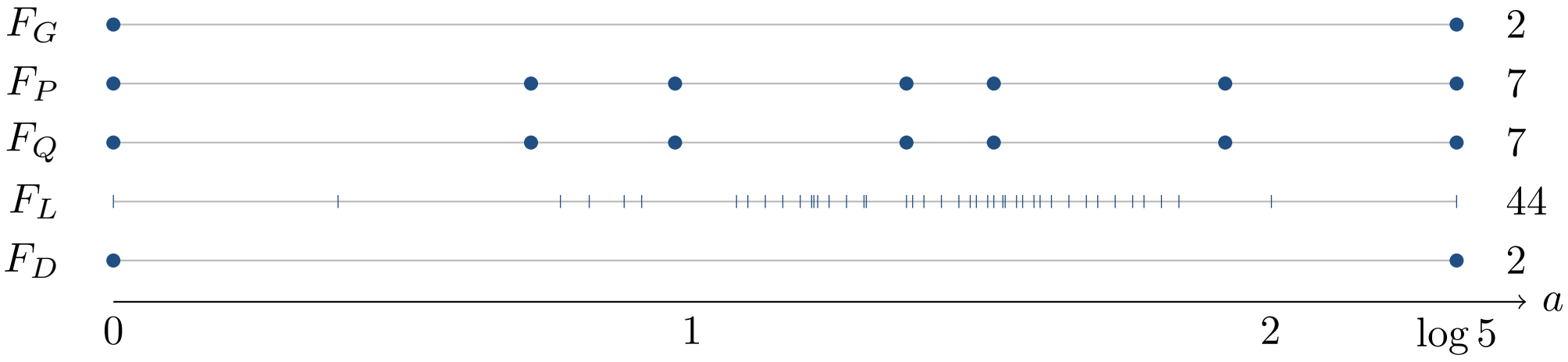
\begin{figure}[!htbp]
\centering
\begin{tikzpicture}[x=4.9cm,y=.5cm,font=\small]
\draw[gray!55] (0,0)--(2.321928094887362,0);\node[left=9pt] at (0,0) {$F_G$};
\fill[bluept] (0.0000000000,0.0000000000) circle (1.7pt);
\fill[bluept] (2.3219280949,0.0000000000) circle (1.7pt);
\node[right=8pt] at (2.321928094887362,0) {2};
\draw[gray!55] (0,-1)--(2.321928094887362,-1);\node[left=9pt] at (0,-1) {$F_P$};
\fill[bluept] (0.0000000000,-1.0000000000) circle (1.7pt);
\fill[bluept] (0.7219280949,-1.0000000000) circle (1.7pt);
\fill[bluept] (0.9709505945,-1.0000000000) circle (1.7pt);
\fill[bluept] (1.3709505945,-1.0000000000) circle (1.7pt);
\fill[bluept] (1.5219280949,-1.0000000000) circle (1.7pt);
\fill[bluept] (1.9219280949,-1.0000000000) circle (1.7pt);
\fill[bluept] (2.3219280949,-1.0000000000) circle (1.7pt);
\node[right=8pt] at (2.321928094887362,-1) {7};
\draw[gray!55] (0,-2)--(2.321928094887362,-2);\node[left=9pt] at (0,-2) {$F_Q$};
\fill[bluept] (0.0000000000,-2.0000000000) circle (1.7pt);
\fill[bluept] (0.7219280949,-2.0000000000) circle (1.7pt);
\fill[bluept] (0.9709505945,-2.0000000000) circle (1.7pt);
\fill[bluept] (1.3709505945,-2.0000000000) circle (1.7pt);
\fill[bluept] (1.5219280949,-2.0000000000) circle (1.7pt);
\fill[bluept] (1.9219280949,-2.0000000000) circle (1.7pt);
\fill[bluept] (2.3219280949,-2.0000000000) circle (1.7pt);
\node[right=8pt] at (2.321928094887362,-2) {7};
\draw[gray!55] (0,-3)--(2.321928094887362,-3);\node[left=9pt] at (0,-3) {$F_L$};
\draw[bluept,line width=.25pt] (0.0000000000,-3.11)--(0.0000000000,-2.89);
\draw[bluept,line width=.25pt] (0.3883802378,-3.11)--(0.3883802378,-2.89);
\draw[bluept,line width=.25pt] (0.7727658568,-3.11)--(0.7727658568,-2.89);
\draw[bluept,line width=.25pt] (0.8225703567,-3.11)--(0.8225703567,-2.89);
\draw[bluept,line width=.25pt] (0.8829613568,-3.11)--(0.8829613568,-2.89);
\draw[bluept,line width=.25pt] (0.9131568569,-3.11)--(0.9131568569,-2.89);
\draw[bluept,line width=.25pt] (1.0771514757,-3.11)--(1.0771514757,-2.89);
\draw[bluept,line width=.25pt] (1.0967604756,-3.11)--(1.0967604756,-2.89);
\draw[bluept,line width=.25pt] (1.1269559757,-3.11)--(1.1269559757,-2.89);
\draw[bluept,line width=.25pt] (1.1571514757,-3.11)--(1.1571514757,-2.89);
\draw[bluept,line width=.25pt] (1.1873469758,-3.11)--(1.1873469758,-2.89);
\draw[bluept,line width=.25pt] (1.2069559757,-3.11)--(1.2069559757,-2.89);
\draw[bluept,line width=.25pt] (1.2109505945,-3.11)--(1.2109505945,-2.89);
\draw[bluept,line width=.25pt] (1.2175424759,-3.11)--(1.2175424759,-2.89);
\draw[bluept,line width=.25pt] (1.2371514757,-3.11)--(1.2371514757,-2.89);
\draw[bluept,line width=.25pt] (1.2673469758,-3.11)--(1.2673469758,-2.89);
\draw[bluept,line width=.25pt] (1.2975424759,-3.11)--(1.2975424759,-2.89);
\draw[bluept,line width=.25pt] (1.3015370947,-3.11)--(1.3015370947,-2.89);
\draw[bluept,line width=.25pt] (1.3709505945,-3.11)--(1.3709505945,-2.89);
\draw[bluept,line width=.25pt] (1.3815370947,-3.11)--(1.3815370947,-2.89);
\draw[bluept,line width=.25pt] (1.4011460945,-3.11)--(1.4011460945,-2.89);
\draw[bluept,line width=.25pt] (1.4313415946,-3.11)--(1.4313415946,-2.89);
\draw[bluept,line width=.25pt] (1.4615370947,-3.11)--(1.4615370947,-2.89);
\draw[bluept,line width=.25pt] (1.4811460945,-3.11)--(1.4811460945,-2.89);
\draw[bluept,line width=.25pt] (1.4917325948,-3.11)--(1.4917325948,-2.89);
\draw[bluept,line width=.25pt] (1.5113415946,-3.11)--(1.5113415946,-2.89);
\draw[bluept,line width=.25pt] (1.5219280949,-3.11)--(1.5219280949,-2.89);
\draw[bluept,line width=.25pt] (1.5375424759,-3.11)--(1.5375424759,-2.89);
\draw[bluept,line width=.25pt] (1.5415370947,-3.11)--(1.5415370947,-2.89);
\draw[bluept,line width=.25pt] (1.5611460945,-3.11)--(1.5611460945,-2.89);
\draw[bluept,line width=.25pt] (1.5717325948,-3.11)--(1.5717325948,-2.89);
\draw[bluept,line width=.25pt] (1.5913415946,-3.11)--(1.5913415946,-2.89);
\draw[bluept,line width=.25pt] (1.6019280949,-3.11)--(1.6019280949,-2.89);
\draw[bluept,line width=.25pt] (1.6215370947,-3.11)--(1.6215370947,-2.89);
\draw[bluept,line width=.25pt] (1.6517325948,-3.11)--(1.6517325948,-2.89);
\draw[bluept,line width=.25pt] (1.6819280949,-3.11)--(1.6819280949,-2.89);
\draw[bluept,line width=.25pt] (1.7015370947,-3.11)--(1.7015370947,-2.89);
\draw[bluept,line width=.25pt] (1.7317325948,-3.11)--(1.7317325948,-2.89);
\draw[bluept,line width=.25pt] (1.7619280949,-3.11)--(1.7619280949,-2.89);
\draw[bluept,line width=.25pt] (1.7815370947,-3.11)--(1.7815370947,-2.89);
\draw[bluept,line width=.25pt] (1.8117325948,-3.11)--(1.8117325948,-2.89);
\draw[bluept,line width=.25pt] (1.8419280949,-3.11)--(1.8419280949,-2.89);
\draw[bluept,line width=.25pt] (2.0019280949,-3.11)--(2.0019280949,-2.89);
\draw[bluept,line width=.25pt] (2.3219280949,-3.11)--(2.3219280949,-2.89);
\node[right=8pt] at (2.321928094887362,-3) {44};
\draw[gray!55] (0,-4)--(2.321928094887362,-4);\node[left=9pt] at (0,-4) {$F_D$};
\fill[bluept] (0.0000000000,-4.0000000000) circle (1.7pt);
\fill[bluept] (2.3219280949,-4.0000000000) circle (1.7pt);
\node[right=8pt] at (2.321928094887362,-4) {2};
\draw[->] (0,-4.7)--(2.4419280948873623,-4.7) node[right] {$a$};
\node[below] at (0,-4.7) {$0$};
\node[below] at (2.321928094887362,-4.7) {$\log5$};
\node[below] at (1,-4.7) {$1$};\node[below] at (2,-4.7) {$2$};
\end{tikzpicture}
\caption{The five discrete sections at $a+b=\log5$. A mark at $a$ represents the entropic pair $(a,\log5-a)$. The counts at right give the number of distinct pairs. The 44 values for $F_L$ come from enumerating Latin-square superpositions.}\label{fig:v5}
\end{figure}

\begin{example}\label{ex:discrete}
\emph{(i) Divisors.}
For $F_G=\langle U_{2,3}^{123,4},U_{2,3}^{124,4}\rangle$, the product bound is exact~\cite[Theorem IV-C.2]{PartI}.
In particular,
\begin{equation}\label{eq:grid}
F_G^*=\{(\log v_1,\log v_2):v_1,v_2\in\vv\},\qquad
T_v=\{\log d:d\mid v\}.
\end{equation}
Here $d$ ranges over the positive divisors of $v$.
At any prime level only the two endpoints are entropic.

\par\smallskip\noindent\hypertarget{ex:discrete-partitions}{\emph{(ii) Integer partitions.}}
Let $P(v)$ be the set of partitions $\boldsymbol\alpha=(\alpha_1,\ldots,\alpha_t)$ of $v$ into positive integers.
Define the entropy of the normalized parts by
\begin{equation}\label{eq:part}
H(\boldsymbol\alpha)=-\sum_{i=1}^t\frac{\alpha_i}{v}\log\frac{\alpha_i}{v}
=\log v-\frac1v\sum_{i=1}^t\alpha_i\log\alpha_i.
\end{equation}
For $F_P=\langle W_2^{12},U_{2,3}^{134,4}\rangle$, the characterization in~\cite[Theorem IV-D.1]{PartI} gives
\begin{equation}\label{eq:partition}
F_P^*=
\bigcup_{v\ge1}\{(H(\boldsymbol\alpha),\log v-H(\boldsymbol\alpha)):\boldsymbol\alpha\in\Pset(v)\}.
\end{equation}
To obtain a point in this set, take independent uniform $X_1,X_3$ on $\mathbb Z_v$ and let $X_4=X_1+X_3$.
Partition $\mathbb Z_v$ into blocks of sizes $\alpha_1,\ldots,\alpha_t$ and let $X_2$ record the block containing $X_1$.
Then $a=H(X_2)=H(\boldsymbol\alpha)$ and $a+b=H(X_1)=\log v$.
For instance, the partition $3=2+1$ gives
\[
(a,b)=(\log3-\tfrac23,\tfrac23).
\]
Thus neither coefficient need be the logarithm of an integer, even though their sum is.
At $v=5$ the seven partitions give seven distinct points.

For $F_Q=\langle U_{2,4},U_{2,3}^{123,4}\rangle$, the entropy region is the set in~\eqref{eq:partition} with just $(1,0)$ and $(\log6,0)$ removed~\cite[Theorem III-B.2]{PartII}.
All other points on those two levels persist.

\par\smallskip\noindent\emph{(iii) Latin-square superpositions.}
A Latin square of order $v$ is a $v\times v$ array in which each symbol occurs once in every row and every column.
The triples consisting of row, column, and symbol form a $\operatorname{VOA}(U_{2,3},v)$.
Two squares are orthogonal if their superposition contains each ordered symbol pair once, in which case the four columns form a $\operatorname{VOA}(U_{2,4},v)$.

For $F_L=\langle U_{2,4},W_2^{12}\rangle$, we need the multiplicities of the ordered pairs even when the squares are not orthogonal.
For two Latin squares $L_1,L_2:\Iv^2\to\Iv$, set
\[
\alpha_{xy}=|\{(i,j)\in\Iv^2:L_1(i,j)=x,\ L_2(i,j)=y\}|,\qquad x,y\in\Iv.
\]
Let $\mathcal L_v$ denote the set of count matrices $\boldsymbol\alpha=(\alpha_{xy})$ obtained in this way.
By~\cite[Theorem III-B.1]{PartII},
\begin{equation}\label{eq:overlap}
T_v=
\left\{\log v-\frac1{v^2}\sum_{x,y\in\Iv}\alpha_{xy}\log\alpha_{xy}:
 \boldsymbol\alpha\in\mathcal L_v\right\},
\end{equation}
where $0\log0=0$.
Each matrix has nonnegative integer entries and all row and column sums equal $v$.
The characterization requires that the counts actually arise from two Latin squares.

At $v=5$, simultaneously relabel rows and columns and relabel the symbols of the first square so that its first row and column are in order.
Independently relabel the symbols of the second square to put its first row in order.
This leaves $56\cdot1344$ pairs to examine.
To distinguish the resulting coefficients exactly, compare the prime exponents of $\prod_{\alpha_{xy}>0}\alpha_{xy}^{\alpha_{xy}}$.
The enumeration gives 44 distinct values of $a$.
For instance, four counts equal to $2$ and seventeen equal to $1$ yield $(a,b)=(\log5-\tfrac8{25},\tfrac8{25})$.

\par\smallskip\noindent\emph{(iv) Uniform decompositions.}
For $A,B\subseteq\Iv$, take the rows of a $\operatorname{VOA}(U_{2,3},v)$ whose first two entries lie in $A\times B$.
These rows form a \emph{unit subarray} if $|A||B|=v$ and every symbol occurs once in the third column.
A \emph{uniform decomposition} consists of $v$ unit subarrays whose rectangles partition $\Iv^2$~\cite[Definitions 2--3]{PartII}.

For $F_D=\langle W_2^{12},W_2^{13}\rangle$, a pair $(a,b)$ is entropic if and only if some Latin square of order $v$ admits a uniform decomposition $(A_i\times B_i)_{i=1}^v$ satisfying~\cite[Theorem III-C.1]{PartII}
\begin{equation}\label{eq:rect}
a=\frac1v\sum_{i=1}^v\log|A_i|,\qquad
b=\frac1v\sum_{i=1}^v\log|B_i|,\quad\text{and}\quad |A_i||B_i|=v\quad(1\le i\le v).
\end{equation}
For prime $v$, each rectangle is a full row or a full column.
A full row and a full column intersect, so a decomposition uses only rows or only columns.
This leaves exactly the two endpoints.
Figure~\ref{fig:v5} compares the five sections at level five.
\end{example}

\FloatBarrier

\Needspace{14\baselineskip}
\noindent\textbf{Faces of degree four.}\quad
The following table collects the six degree-four examples with both ranks at least two and the descriptions of their entropy regions~\cite{PartI,PartII}.
\begin{center}\small
\begin{tabular}{@{}lll@{}}\toprule
Face&Type&Characterization\\\midrule
$\langle U_{3,4},U_{2,3}^{123,4}\rangle$&II&Full segments $S_v$, \eqref{eq:exactB}\\
$\langle U_{2,3}^{123,4},U_{2,3}^{124,4}\rangle$&III&Integer products, \eqref{eq:grid}\\
$\langle W_2^{12},U_{2,3}^{134,4}\rangle$&III&Number partitions, \eqref{eq:partition}\\
$\langle U_{2,4},U_{2,3}^{123,4}\rangle$&III&Number partitions with two endpoints removed\\
$\langle U_{2,4},W_2^{12}\rangle$&III&Latin-square superpositions, \eqref{eq:overlap}\\
$\langle W_2^{12},W_2^{13}\rangle$&III&Uniform decompositions, \eqref{eq:rect}\\\bottomrule
\end{tabular}
\end{center}
The absence of Type I in degree four follows directly from $\TT$.
The connected nonloop restriction of $M_2$ has rank at least two, so $|C|\ge3$.
Also, $P_1$ spans $M_1$, so $|P_1|\ge2$.
Hence the minimum degree for Type I is five, attained by $F_T$ in Example~\ref{ex:off}.
At equality, $|C|=3$ and $|P_1|=2$ force both matroids to have rank two.
The three elements of $C$ form a triangle in $M_2$ and belong to a single parallel class in $M_1$.
Connectedness forces the other two elements into separate classes in $M_1$, determining the pair up to relabeling and exchange of the rays.

\FloatBarrier\Needspace{12\baselineskip}

\subsection{Type IV. Faces with no interior entropy function}\label{sec:V}
If each ray contains a nonzero entropy function, independent addition gives an interior point.
Thus a face of Type IV must have $\chi_{M_i}=\{1\}$ for at least one $i$.
In particular, Type IV is impossible when both matroids have rank two.
Under $\TT$, the condition on the p-characteristic sets is also sufficient by Theorem~\ref{thm:Texact}.
Outside $\TT$, a face can contain interior entropy functions even when both generating rays are non-entropic. \hyperref[app:two-rays]{Appendix~B} constructs a Type~III face with this property.

The next two examples illustrate different ways of excluding every interior point.
The first uses the exact formula under $\TT$.
The second uses a linear information inequality that is tight on one ray and violated on the other.

\begin{example}\label{ex:iv}
\textnormal{(i)} \emph{A pair satisfying $\TT$.}
Let $C$ be the ground set of $V_8$ and add two elements $p,q$.
Let $M_1$ have rank two with parallel classes $C,\{p\},\{q\}$, and let $M_2$ be $V_8$ with $p,q$ added as loops.
Then $\chi_{M_1}=\chi_{U_{2,3}}=\vv$ and $\chi_{M_2}=\chi_{V_8}=\{1\}$ by Section~\ref{sec:r1non}.
Theorem~\ref{thm:Texact} gives
\[
F^*=\{(\log v,0):v\in\vv\}.
\]

\noindent\textnormal{(ii)} \emph{An elementary quotient.}
Add an element $e$ parallel to $1$ in $V_8$ to obtain $N$.
Set $M_1=N\setminus e=V_8$ and $M_2=N/e$.
Here $\QQ$ holds and $\chi_N=\{1\}$.
To check the face dimension, impose $\bh(\varnothing)=0$ and collect the elemental equalities common to both ranks.
The resulting $1089$ rows on $255$ nonempty coordinates have $253$ pivots modulo two.
Their real rank is therefore at least $253$, and the two independent rank vectors in the kernel give the matching upper bound.
Both matroids are connected on their nonloops, so their two extreme rays span a face of dimension two.

Grouping the elements into the four pairs of~\eqref{eq:ZYcertificate} sends $\br_1$ to the degree-four V\'amos polymatroid.
The grouped $\br_2$ is $\br_{U_{1,4}}+\br_{U_{2,3}^{234,4}}$. These two summands and the grouped $\br_1$ are linearly independent, so the grouped pair cannot lie in a two-dimensional face.
We therefore apply the Zhang--Yeung inequality directly to the four blocks. The expression in~\eqref{eq:ZYcertificate} takes values $-1$ and $0$ on $\br_1$ and $\br_2$, respectively.
Consequently, $0\le\Lambda(a\br_1+b\br_2)=-a$ at every entropic point.
The axis characterization~\eqref{eq:axes} gives
\begin{equation}\label{eq:Vamos}
F^*=\{(0,\log v):v\in\chi_{M_2}\}.
\end{equation}
For $a+b\le\log6$, the only points are $(0,0)$, $(0,\log4)$, and $(0,\log5)$.
Indeed, $(M_2/3)|_{\{2,5,6,7,8\}}$ is $U_{2,5}$, excluding $v=2,3,6$~\cite[Example~4]{VOA}.
For $v=4,5$, a representation of $M_2$ is given by the columns of
\[
 \begin{pmatrix}
 0&0&1&1&0&0&1&1\\
 0&0&0&0&1&1&1&1\\
 0&1&0&1&0&1&x&y
 \end{pmatrix}.
\]
Over $\mathbb F_4$ take $(x,y)=(\omega,\omega+1)$ with $\omega^2+\omega+1=0$.
Over $\mathbb F_5$ take $(x,y)=(3,4)$.
\end{example}

\medskip\noindent\textbf{What remains open.}\quad
Theorems~\ref{thm:r1classification} and~\ref{cor:classification} classify all two-dimensional matroidal faces.
The classification leaves a specific existence question for elementary quotients.
If $\chi_{M_1}=\chi_{M_2}=\{1\}$, can the relative interior of such a face contain an entropy function?
If so, can it contain a nondegenerate entropic segment?
The array bound~\eqref{eq:Bbounds} alone cannot decide these questions.

\clearpage
\section*{Appendix A. The Fano example}
\begingroup\small
\phantomsection\label{app:fano}
\addcontentsline{toc}{section}{Appendix A. The Fano example}
We prove the assertions of Example~\ref{ex:segments}(ii) directly. Label the nonzero vectors of $\mathbb F_2^3$ by $1,\ldots,7$ in binary and take $e=7$.
For $M_1=F_7\setminus e$ and $M_2=F_7/e$, the parallel classes of $M_2$ are the \emph{opposite pairs} $16,25,34$.
The triangles of $M_1$ are $123,145,246,356$.
Every nonopposite pair belongs to exactly one of these triangles. Each triangle restricts both matroids to $U_{2,3}$.

\medskip\noindent\textbf{The face.}\quad
Let $\bh$ belong to the smallest face containing both rank functions.
On a triangle, each pair is independent and has the same rank as the triangle in both matroids.
The corresponding equalities for $\bh$ force the three singleton values to agree.
Since the triangles overlap, all singletons have a common value $c$, and each nonopposite pair and each triangle has value $2c$.
A set of rank three in $M_1$ spans both matroids, so its value is $s=\bh(N_6)$.
For an opposite pair $ij$ and any third index $t$, both ranks satisfy $\br_\ell(j;t\mid i)=0$.
Hence $\bh(ij)+2c=c+s$. This accounts for all subsets and gives
\[
 \bh=(s-2c)\br_1+(3c-s)\br_2 .
\]
Monotonicity and subadditivity on a basis of $M_1$ give $2c\le s\le3c$.
Thus the two distinct rays span a two-dimensional face.

\medskip\noindent\textbf{The support at a fixed level.}\quad
Suppose $a+b=\log v$ with $v\ge2$ and let $X$ characterize $(a,b)$.
Since $12$ is independent in both matroids, Lemma~\ref{lem:uniform} and~\eqref{eq:sx} give $a_x+b_x=\log v$ on every supported row $x$. All six coordinates are uniform on $v$ symbols.
An opposite pair $P$ has ranks $(2,1)$ and $N_6$ has ranks $(3,2)$. By~\eqref{eq:sx},
\[
 p(x_P)=v\,p(x).
\]
Thus each supported value of $X_P$ has exactly $v$ extensions, all equally likely. In fact it has one extension for each value of any prescribed third coordinate, since $P$ together with that coordinate spans both matroids.

On each triangle, every two variables are independent and determine the third. Thus each triangle gives a Latin square.
Write $x=(i,t,c',d',u,j)$ in coordinate order. Denote the row permutations of the four squares by $f_i,g_i,h_j,k_j$, so that
\[
 c'=f_i(t)=k_j(u),\qquad d'=g_i(u)=h_j(t).
\]
Relabel the symbols of columns $1,2,3$ to make $f_0=\mathrm{id}$ and $f_i(0)=i$.
Choose a supported row with $i=t=0$ and give its sixth entry label $0$.
Label columns $4$ and $5$ successively so that $h_0=g_0=\mathrm{id}$, then relabel column $6$ by $j\mapsto h_j(0)$, which fixes $0$.
Now $h_j(0)=j$. The extensions of $(i,j)=(0,0)$ are $(0,t,t,t,t,0)$ for all $t$, so $k_0=\mathrm{id}$ as well.

\medskip\noindent\textbf{A common relation.}\quad
Join two supported rows if they agree on an opposite pair.
In the component of the zero row, let $E,B,C$ be the sets of ordered pairs projected onto $16,25,34$, respectively.
Every opposite pair occurring in this component has all its extensions in the component.
Setting $i=0$ therefore gives $B=C$ in both directions, since then $(c',d')=(t,u)$.
Setting $j=0$ gives $(c',d')=(u,t)$, so $C=B^{\mathsf T}$.
Setting $t=0$ gives $(c',d')=(i,j)$, so $C=E$.
The three relations thus coincide with a symmetric relation $R$ containing every diagonal pair.

Write $R(t)=\{u:(t,u)\in R\}$. Extending each allowed pair $(t,u)$ by a prescribed $i$ or $j$, and conversely extending $(c',d')$ by that same value, gives
\[
 g_i(R(t))=R(f_i(t)),\qquad k_j(R(t))=R(h_j(t)).
\]
The second identity uses the symmetry of $R$.
Taking $t=0$ in the first shows that $|R(i)|=|R(0)|$ for every $i$. Denote this common size by $d$.

\clearpage
\noindent\textbf{Levels three and five.}\quad
For $v=3,5$, removing the diagonal of $R$ gives a simple $(d-1)$-regular graph on an odd number of vertices.
The degree sum $v(d-1)$ is even, so $d$ is odd.
The only possibilities are $d=1$, $d=v$, and $(v,d)=(5,3)$.

We first exclude $(5,3)$. The graph is then a five-cycle, and the $R(t)$ are its closed neighborhoods.
Two distinct vertices are adjacent exactly when their closed neighborhoods intersect in two vertices.
The identity $g_i(R(t))=R(f_i(t))$ shows that $f_i$ preserves these intersection sizes and hence is an automorphism.
It follows that $g_i(R(t))=f_i(R(t))$ for every $t$.
The permutation $f_i^{-1}g_i$ fixes each neighborhood setwise and therefore fixes each vertex, since distinct vertices belong to distinct collections of neighborhoods.
Thus $g_i=f_i$. The other identity gives $k_j=h_j$ in the same way.

The permutations $f_i,h_j$ are rotations of the cycle. Their zeroth rows are the identity, and the Latin property excludes a fixed point in any other row, whereas every reflection of a five-cycle fixes a vertex.
Choose $(i,j)\in R$ with $i\ne j$.
All $v$ extensions must satisfy $u=f_i^{-1}h_j(t)$ and $f_i(t)=h_j(u)$.
Consequently $(f_i h_j^{-1})^2=\mathrm{id}$. This is impossible because $f_i(0)=i$ and $h_j(0)=j$ make the two rotations distinct.

If $d=1$, the component contains exactly the diagonal pairs on each of $16,25,34$.
For each $i$ and $t$, the extension of $(i,i)$ has $u=t$ and $c'=d'$, so $f_i=g_i=h_i=k_i$.
An off-diagonal pair $(i,j)$ in any other component would again give $(f_i f_j^{-1})^2=\mathrm{id}$.
The Latin property makes this permutation fixed-point-free, which is impossible for an involution on an odd set.
Thus the zero component contains the whole support and has $v^2$ rows.
If $d=v$, it contains every pair on $16$, so it again exhausts the support, now with $v^3$ rows.

Rows joined by an edge have equal probabilities.
Hence in both cases the entire law is uniform, and $H(X_{N_6})=2\log v+a$ gives $a=0$ or $a=\log v$.
For independent uniform $U,V,W$ on $\mathbb Z_v$, these two endpoints are characterized, respectively, by
\[
 (U,V,U+V,U+V,V,U)\qquad\text{and}\qquad
 (U,V,U+V,W,U+W,V-W).
\]

In the first tuple the opposite coordinates agree and any two nonopposite coordinates determine $U,V$.
In the second, the $3\times3$ minors of the coefficient matrix vanish exactly on the four triangles and are $\pm1$ otherwise. Each pair occurs in a nonsingular triple, so these minors verify all the required ranks.

\medskip\noindent\textbf{Level six.}\quad
Let $U,V$ be independent and uniform in $\mathfrak S_3$. Independently, let $Z$ have mass $1-\theta$ at the identity and $\theta/3$ at each transposition. Put
\[
 X_{N_6}=(U,V,UV,UZV,ZV,UZ).
\]
Since $Z^2$ is the identity, $X_3=X_1X_2=X_6X_5$ and $X_4=X_1X_5=X_6X_2$.
Conditional on each supported value of $Z$, the two factors in each product are independent and uniform.
Thus each triangle has the same conditional law for every such value, and all nonopposite pairs have entropy $2\log6$.
Each opposite pair is equivalent by a bijection to one of
\[
 (U,Z),\qquad(V,Z),\qquad(UV,V^{-1}ZV),
\]
respectively. The last pair has independent entries because $UV$ is independent of $(V,Z)$, and $V^{-1}ZV$ has the law of $Z$ by conjugation invariance.
All three opposite pairs have entropy $\log6+H(Z)$.
Every triple other than the four triangles determines the full row by the product identities. Indeed, an opposite pair and any third entry suffice, and a triple without an opposite pair that is not a triangle determines the opposite of its third entry from its first two.
The row determines $U,V,Z$, so every rank-three set has entropy $2\log6+H(Z)$.

It follows that $a=H(Z)=h_2(\theta)+\theta\log3$ and $b=\log6-a$, with $h_2$ the binary entropy.
As $\theta$ varies from $0$ to $3/4$, $a$ ranges from $0$ to $2$. The translated segment in Example~\ref{ex:segments}(ii) supplies $[\log3,\log6]$, proving $T_6=[0,\log6]$.

\medskip\noindent\textit{Computational check.}
The programs included at the end of the source file independently enumerate the normalized Latin squares at levels three and five and verify all $64$ projections of the level-six construction.
\endgroup
\clearpage
\section*{Appendix B. An entropic interior point with two non-entropic rays}
\phantomsection\label{app:two-rays}
\addcontentsline{toc}{section}{Appendix B. Two non-entropic rays}
\begingroup
\small
We prove the assertion in Section~\ref{sec:V}. Write $V=V_8$ with the labeling of Section~\ref{sec:r1non} and $U=U_{3,8}$.
Take two copies $L,R$ of $N_8$ meeting only at $p$, the element labeled $1$ in each copy.
Let $P_p$ denote parallel connection retaining $p$~\cite[Sec.~7.1]{Oxley}. Put
\[
 M_1=P_p(V_L,U_R),\qquad M_2=P_p(U_L,V_R).
\]
We show that these matroids span a two-dimensional face of Type~III and that $(\log49,\log49)$ belongs to its entropy region.

\medskip

\noindent\textbf{The local face.}\quad
First consider the smallest face containing $\br_V$ and $\br_U$.
For any $\bh$ in it, the value on each set of size at most three is the sum of its singleton values, since both ranks have this property.
On each of the five circuit-hyperplanes of $V$, deleting any one element preserves both ranks.
The four triple sums on a circuit-hyperplane therefore agree, so its four singleton values agree.
These sets overlap and cover $N_8$. Write $w$ for the common singleton value and $s=\bh(N_8)$.
Every set spanning $V$ spans $U$ and hence has value $s$.
This accounts for every subset. Monotonicity and subadditivity on a basis of $V$ give $3w\le s\le4w$, so
\[
 \bh=(s-3w)\br_V+(4w-s)\br_U.
\]
Thus the two local ranks span a face.

\medskip\noindent\textbf{The parallel connections.}\quad
For $S\subseteq (L\cup R)\setminus\{p\}$, put $S_L=S\cap L$, $S_R=S\cap R$ and $Sp=S\cup\{p\}$.
For a local matroid $D$, let $c_D(T)=1$ if $T$ spans $p$ in $D$ and $0$ otherwise.
The rank function $\br$ of $P_p(D_L,E_R)$ satisfies
\[
\begin{aligned}
 \br(S)&=\br_{D_L}(S_L)+\br_{E_R}(S_R)-c_{D_L}(S_L)c_{E_R}(S_R),\\
 \br(Sp)&=\br_{D_L}(S_Lp)+\br_{E_R}(S_Rp)-1.
\end{aligned}
\]
Indeed, a circuit crossing the two sides is the union of a circuit through $p$ on each side with $p$ removed.
The union of local bases of $S_L,S_R$ contains such a circuit exactly when both span $p$.
In that case it contains just one, obtained from the two fundamental circuits of $p$.
Removing one element of that circuit gives a basis of $S$.
For $Sp$, combine local bases containing $p$.

Both $V$ and $U$ are connected, so the two connections are connected. Each contains a restriction isomorphic to $V$.
The Zhang--Yeung certificate in Section~\ref{sec:r1non} therefore excludes every positive entropic multiple of either rank.
Let $\bh$ lie in the smallest face containing the two ranks.
Common tight inequalities on a restriction lift to common tight inequalities on the full set.
The local calculation gives
\[
 \bh_L=x\br_{V_L}+y\br_{U_L},\qquad
 \bh_R=z\br_{U_R}+t\br_{V_R},\qquad
 w=\bh(p)=x+y=z+t,
\]
where all four coefficients are nonnegative.
Since submodularity for $S_Lp,S_Rp$ is tight on both ranks, we have
\[
 \bh(Sp)=\bh_L(S_Lp)+\bh_R(S_Rp)-w .
\]
On either side, the possible pairs $(c_V,c_U)$ are $(0,0),(0,1),(1,1)$, since no set of at most two elements avoiding $p$ spans $p$ in $V$.
For $S_L=S_R=235$ in the respective labelings, both pairs are $(0,1)$.
The rank formulas give two common tight equalities,
\[
 \bh(Sp)=\bh(S)=\bh_L(S_L)+\bh_R(S_R).
\]
Substitution gives $x+t=w$, hence $z=x$ and $t=y$.

\clearpage
\noindent
For $p\notin S$, if one side has pattern $(0,0)$, the value of $\bh(S)$ is the sum of the two local values.
If one side has pattern $(1,1)$, then $\bh(S)=\bh(Sp)$.
If both sides have pattern $(0,1)$, the two equalities used for $235$ hold again.
In each case the indicated equalities hold for both ranks and determine $\bh(S)$.
Thus $\bh=x\br_{M_1}+y\br_{M_2}$, proving that the two distinct rays span a two-dimensional face.

\medskip\noindent\textbf{Local subspaces.}\quad
We first represent the sum $\br_V+\br_U$ by subspaces over $\mathbb F_7$.
Let $f,g$ be polynomials of degree at most two and let $Z$ be another scalar.
The six coefficients and $Z$ are seven independent coordinates.
Use $f(\infty)$ and $g(\infty)$ for the quadratic coefficients.
For the pairs $A=12$, $B=34$, $C=56$, $D=78$, take the two linear forms at each element from the following array, with the positive argument first in each $\pm$ pair.
\[
\begin{array}{c@{\qquad}cccc}
\toprule
 & A & B & C & D\\
\midrule
 1 & f(\pm1)&f(\pm2)&(f(0),f(\infty)) & f(\pm3)+Z\\
 2 & g(\pm1)&g(\pm2)&g(\pm3)+Z & (g(0),g(\infty))\\
\bottomrule
\end{array}
\]
Write $W_i$ for the span of the two forms at $i$ and $W_T=\sum_{i\in T} W_i$.
We claim that
\[
 \dim W_T=\br_V(T)+\br_U(T)\qquad(T\subseteq N_8).
\]
When $Z=0$, the projection to $T$ has dimension $2\br_U(T)$ by interpolation.
For $|T|\le3$ it is already surjective.
For $|T|=4$, allowing $Z$ to vary adds one dimension unless each row's shift can be absorbed by varying its polynomial.

In the first row the shift vanishes if $T$ misses $D$.
If $T$ meets $D$ in one element, no quadratic can vanish on the other three evaluations and equal one at that element.
If $T$ contains $D$, a polynomial with value one at both $3$ and $-3$ has zero linear coefficient.
It can vanish at two other positions precisely when they form $A$ or $B$.
Indeed, for $s=1,2$ the polynomial $(x^2-s^2)/(9-s^2)$ works, and a zero at $\infty$ would force a constant polynomial.
The second row interchanges $C,D$.
Both shifts can therefore be absorbed exactly on $AB,AC,AD,BC,BD$, the five circuit-hyperplanes of $V$.
Every larger set contains a basis of $V$, proving the claim.

\medskip\noindent\textbf{Identifying the two copies of $W_p$.}\quad
Extend scalars to $\mathbb F_{49}=\mathbb F_7(\theta)$, where $\theta^2=3$.
In bases over $\mathbb F_7$, identify the right-hand $W_p$ with the left-hand $W_p$ by the matrix
\[
 G=\begin{pmatrix}\theta&5\\1&\theta\end{pmatrix}.
\]
Its determinant is $3-5\ne0$.
It maps each line defined over $\mathbb F_7$ to a line that has no nonzero vector over $\mathbb F_7$.
Indeed, if $Gv$ were proportional to a vector over $\mathbb F_7$ for $0\ne v\in\mathbb F_7^2$, comparing coefficients of $1$ and $\theta$ would make $v$ an eigenvector of $G-\theta I$.
Its characteristic polynomial $x^2-5$ has no root in $\mathbb F_7$.

Take the quotient of the direct sum of the two local spaces by $\{(Gz,-z):z\in W_{p,R}\}$.
The images of the two spaces intersect in the common plane $W_p$.
On each side the local dimension formula gives $\dim(W_T\cap W_p)=c_V(T)+c_U(T)$ for $p\notin T$.
Every one-dimensional intersection is defined over $\mathbb F_7$ before identification.
Thus two such lines are distinct after identification.
Using the three possible patterns gives
\[
 \dim(W_{S_L}\cap W_{S_R})=c_{V_L}(S_L)c_{U_R}(S_R)+c_{U_L}(S_L)c_{V_R}(S_R).
\]
The rank formulas now give $\dim W_S=\br_{M_1}(S)+\br_{M_2}(S)$.
For sets containing $p$, the intersection has dimension two and the same identity follows.
Evaluate bases of the $W_i$ on a uniform vector in the dual of this twelve-dimensional quotient.
The entropy on every subset is its projection dimension times $\log49$.
This gives the claimed interior point.
Both matroids have rank six, so $\QQ$ fails in both orders.
Since neither ray is entropic, Corollary~\ref{cor:Toff} and Theorem~\ref{thm:B} give Type~III.
\endgroup
\clearpage
\begingroup\normalsize
\pdfbookmark[1]{AI Disclosure}{aidisclosure}
\section*{AI Disclosure}
The authors developed the results in Section~\ref{sec:rankone} without AI assistance and presented them in their ISIT~2026 paper~\cite{RankOne}.
For the work reported in Section~\ref{sec:main}, the authors used GPT (OpenAI) to help develop and check proofs, write verification code, and revise the exposition.
The authors take full responsibility for the content of this paper.

\pdfbookmark[1]{References}{biblio}

\endgroup
\end{document}